\documentclass[10pt,aps,prx,superscriptaddress,notitlepage, amsfonts,longbibliography, twocolumn]{revtex4-2}

\usepackage{graphicx}

\usepackage{amsmath,amssymb,amsthm,mathtools,mathrsfs}
\usepackage{srcltx}

\usepackage{bm,braket,comment}
\usepackage{xcolor}
\usepackage{longtable}
\usepackage{enumerate}
\usepackage{multirow}
\usepackage{url}

\newtheorem{theorem}{Theorem}
\newcommand{\restatedtheoremheading}{}
\newtheorem*{restatedtheorem}{\restatedtheoremheading}

\newenvironment{theoremrestatement}[1]{
    \begingroup
    \renewcommand{\restatedtheoremheading}
    {Theorem~\ref{#1} (restated)}
    \begin{restatedtheorem}
}{
    \end{restatedtheorem}
    \endgroup
}

\newtheorem{lemma}{Lemma}
\newtheorem{corollary}{Corollary}
\newtheorem{proposition}{Proposition}

\newcommand{\bout}[1]{}

\newcommand{\tr}{\operatorname{tr}}

\newcommand{\rank}{\operatorname{rank}}
\newcommand{\spec}{\operatorname{spec}}
\newcommand{\diam}{\operatorname{diam}}
\newcommand{\ran}{\operatorname{ran}}
\newcommand{\id}{\operatorname{id}}
\newcommand{\Sym}{\operatorname{Sym}}
\newcommand{\Var}{\operatorname{Var}}

\newcommand{\GP}{\mathrm{GP}}
\newcommand{\TC}{\mathrm{TC}}
\newcommand{\TO}{\mathrm{TO}}
\newcommand{\LO}{\mathrm{LO}}
\newcommand{\LOCC}{\mathrm{LOCC}}
\newcommand{\Cov}{\operatorname{Cov}}

\newcommand{\ee}{\mathrm{e}}
\newcommand{\HH}{\mathcal{H}}
\newcommand{\QQ}{\mathcal{Q}}
\newcommand{\MM}{\mathcal{M}}
\newcommand{\LL}{\mathcal{L}}

\newcommand{\states}{\mathcal{S}}
\newcommand{\ops}{\mathcal{L}}

\newcommand{\proj}[1]{\ket{#1}\bra{#1}}

\newcommand{\norm}[1]{\left\lVert#1\right\rVert}
\newcommand{\td}[2]{\mathrm{T}\!\left(#1,#2\right)}
\newcommand{\secname}[1]{Sec.~\ref{#1}}
\newcommand{\subsecname}[1]{Subsec.~\ref{#1}}

\usepackage{hyperref}
\hypersetup{colorlinks=true,linkcolor=blue,citecolor=blue,urlcolor=blue}

\begin{document}

\title{Asymptotic conversion rates in multi-resource theories involving Lie group symmetries}

\author{Yosuke Mitsuhashi}
\email{yosuke.mitsuhashi@riken.jp}
\affiliation{Analytical Quantum Complexity RIKEN Hakubi Research Team, RIKEN Center for Quantum Computing (RQC), Wako, Saitama 351-0198, Japan}

\author{Hiroyasu Tajima}
\email{hiroyasu.tajima@inf.kyushu-u.ac.jp}
\affiliation{Department of Informatics, Faculty of Information Science and Electrical Engineering, Kyushu University, 744 Motooka, Nishi-ku, Fukuoka 819-0395, Japan}
\affiliation{JST, FOREST, 4-1-8 Honcho, Kawaguchi, Saitama 332-0012, Japan}

\begin{abstract}
We determine the asymptotic state conversion rates in multi-resource theories involving compact Lie group symmetries. 
In particular, we consider the interplay of asymmetry with entanglement and athermality. 
We investigate state conversion under local operations and classical communication (LOCC), thermal operations (TO), and Gibbs-preserving operations (GP), each subject to an additional Lie group symmetry constraint. 
We show that, in all three cases, the optimal conversion rate is given by the minimum of the ratio of the relevant resource measures (entanglement entropy or nonequilibrium free energy) and the conversion rate under the corresponding covariance constraints alone, which include both time-translation covariance and the additional Lie group covariance in the case of TO. 
For LOCC, the formula holds for bipartite pure states with positive input entanglement, whereas for TO and GP it holds for arbitrary finite-dimensional states.
We further show that, for every positive-dimensional compact Lie group, counterexamples to the rate formula exist in the absence of input entanglement. 
By taking the additional Lie group to be trivial, we resolve the previously open problem of determining the asymptotic conversion rate under TO for general quantum states. 
Our proofs are based on a unified strategy of extracting almost all of the entanglement or athermality while preserving the information about the group orbit, and using a sublinear amount of the extracted resource to transform this information. 
Furthermore, for ordinary unitary representations, we obtain explicit expressions for the conversion rates in terms of quantum geometric tensors and symmetry subgroups.
\end{abstract}

\maketitle

\let\oldaddcontentsline\addcontentsline
\renewcommand{\addcontentsline}[3]{}

\onecolumngrid

\section{Introduction}\label{sec:introduction}

The richness of physical phenomena often originates from the interplay of different physical principles and constraints.
In quantum many-body physics, the interplay of symmetry and entanglement gives rise to nontrivial structures in quantum phases~\cite{pollmann2010entanglement}, while the simultaneous conservation of charge and dipole moment leads to excitations with restricted mobility~\cite{pretko2017subdimensional}.
In quantum thermodynamics, quantum correlations can enable work extraction during information erasure~\cite{delrio2011thermodynamic}, and the interplay of energy conservation and quantum coherence leads to constraints on thermodynamic processes beyond those imposed by free energy~\cite{lostaglio2015description,lostaglio2015quantum}.
These examples motivate a general question: How can the effects of multiple physical constraints be understood from those of the individual constraints?

Resource theories provide a framework for systematically investigating this question by characterizing the transformations allowed under given physical constraints~\cite{chitambar2019quantum}.
A central task is to convert many independent copies of an input state into copies of a target state with an error that vanishes as the number of inputs increases.
This approach identifies entanglement entropy as the quantity that determines the optimal conversion rates between bipartite pure states under local operations and classical communication (LOCC)~\cite{bennett1996concentrating}, and nonequilibrium free energy as the rate-determining quantity for energy-incoherent thermodynamic states and for Gibbs-preserving operations (GP)~\cite{brandao2013resource,wang2019resource,buscemi2019information}.
Multi-resource theories extend this approach to simultaneous restrictions~\cite{sparaciari2020first}.
Their successes include a two-resource description of pure-state entanglement under particle-number superselection~\cite{schuch2004nonlocal} and a general theory combining finite-group asymmetry with other resources~\cite{mitsuhashi2026finite}.
Quantum thermodynamic results include conversion laws with auxiliary resources~\cite{brandao2013resource,sparaciari2017resource,gour2022role}, characterizations using correlated catalysts~\cite{shiraishi2025quantum,shiraishi2025recovery}, and a theorem on unassisted asymptotic pure-state conversion under thermal operations (TO)~\cite{yamanouchi2026optimal}.
These advances leave open the unassisted asymptotic conversion law under TO for arbitrary quantum states, as well as the corresponding general rate laws when continuous symmetry is combined with LOCC or thermodynamic restrictions.

Here we determine these rates for multi-resource theories involving compact Lie group symmetries.
Theorems~\ref{thm:locc-rate}, \ref{thm:TO-rate}, and \ref{thm:GP-rate} show that the optimal rate under symmetry-constrained LOCC, TO, and GP is the minimum of two quantities: the ratio of the relevant resource measures and the conversion rate under the corresponding covariance constraints alone.
The resource measure is entanglement entropy for LOCC and nonequilibrium free energy for TO and GP.
In the TO case, the covariance constraint includes time translations and the additional group symmetry jointly; GP requires only the additional group covariance.
The LOCC theorem applies to bipartite pure states with positive input entanglement, whereas the thermodynamic theorems apply to arbitrary finite-dimensional states.
Proposition~\ref{prop:locc-product-obstruction} shows that the entanglement assumption cannot be removed in general: transferring a local pure-state orbit that varies along a continuous one-parameter subgroup to the other party has zero rate under covariant LOCC, even though a global covariant channel can transfer the state exactly.
Corollary~\ref{cor:ordinary-TO}, obtained by taking the additional group to be trivial in Theorem~\ref{thm:TO-rate}, resolves the unassisted TO conversion problem for general quantum states. Our results on thermal operations are also presented in a companion Letter~\cite{companionletter}.
For ordinary unitary representations, Corollaries~\ref{cor:locc-qgt} and \ref{cor:thermo-qgt} combine these results with the asymmetry characterizations of Refs.~\cite{yamaguchi2026pure,yamaguchi2026quantifying} to give explicit rate expressions in terms of quantum geometric tensors and symmetry subgroups.

The proofs use a common strategy for achieving every rate strictly below the two constituent bounds.
We first separate almost all of the entanglement or athermality from the degrees of freedom that retain the information about the group orbit.
These remaining degrees of freedom are transferred to compressed systems, where the required conversion can be implemented at a resource cost that grows sublinearly with the input copy number.
The remaining extracted resource then supplies the formation of the target state.
The construction acts uniformly on the whole input orbit, preserving the group parameter in the target orbit, so averaging the resulting channel imposes exact covariance without increasing the error.
This separates the leading resource balance from the cost of processing the symmetry information.
The LOCC and thermodynamic proofs realize this strategy through different physical operations.

The paper is organized as follows.
Section~\ref{sec:entanglement} establishes the LOCC rate theorem, the product-state obstruction, and the explicit quantum-geometric expression.
Section~\ref{sec:thermodynamics} proves the TO and GP rate theorems and their quantum-geometric forms.
Section~\ref{sec:discussion} discusses the implications and remaining questions.
Appendix~\ref{app:auxiliary} collects auxiliary estimates and constructions used in the proofs.

\section{Symmetry-constrained entanglement}\label{sec:entanglement}

We establish the optimal conversion rate for bipartite pure states under $G$-covariant LOCC, examine the necessity of positive input entanglement, and give an explicit quantum-geometric expression for the rate.

\subsection{Setup and main result}\label{sec:locc-setting}

Let $\psi=\proj\psi$ and $\phi=\proj\phi$ be pure states on fixed finite-dimensional bipartite systems
$\HH=\HH_A\otimes\HH_B$ and $\HH'=\HH'_A\otimes\HH'_B$, respectively.
We denote by $\states(\mathcal V)$ the set of all density operators on $\mathcal V$, $\ops(\mathcal V)$ for linear operators on $\mathcal V$, and define the trace distance as
$\mathrm T(\rho, \sigma):=\norm{\rho-\sigma}_1/2$. 
For a bipartite pure state $\omega$, we define its entanglement entropy by
\begin{align}
    &E(\omega):=S(\omega_A)=S(\omega_B),
    \label{eq:locc-entanglement}\\
    &S(\rho):=-\tr(\rho\ln(\rho)).
    \label{eq:von-neumann-entropy}
\end{align}

We first introduce the classes of local operations (LO) and local operations and classical communication (LOCC).
We define an LO channel as a tensor product $\mathcal A\otimes\mathcal B$ of local completely positive and trace-preserving (CPTP) maps.
These maps include introducing local auxiliary states and discarding local subsystems.
We define LOCC as the class of channels implemented by local operations and classical communication between the parties.
All protocols constructed below have finitely many rounds and finitely many classical outcomes for each fixed input and output copy number.
We assume no access to free shared entangled states, catalysts, or quantum communication.

Let $G$ be a fixed compact Lie group with finite-dimensional projective unitary representations
$U_A(g), U_B(g)$ on the input systems and $U'_A(g), U'_B(g)$ on the output systems.
We denote 
\begin{align}
    &U(g):=U_A(g)\otimes U_B(g),
    \label{eq:locc-input-representation}\\
    &U'(g):=U'_A(g)\otimes U'_B(g),
    \label{eq:locc-output-representation}\\
    &\mathcal U_g(X):=U(g)XU(g)^\dag,
    \label{eq:locc-conjugations}\\
    &\mathcal U'_g(Y):=U'(g)YU'(g)^\dag.
    \label{eq:locc-output-conjugation}
\end{align}
We assume continuity of the projective representations, i.e., continuity of the associated conjugation actions. 
The input and output representations and their cocycles need not coincide. 

We denote by $\Cov_G$ the class of CPTP maps $\mathcal N$
satisfying
$\mathcal N\circ\mathcal U_g
=\mathcal U'_g\circ\mathcal N$
for every $g\in G$.
We define
\begin{align}
    &\LOCC_G:=\LOCC\cap\Cov_G.
    \label{eq:locc-symmetric-class}
\end{align}
For tensor powers, covariance uses $U(g)^{\otimes n}$ and $U'(g)^{\otimes m}$.
We require the overall channel to be $G$-covariant on its full input space.
We do not require each intermediate local operation to be $G$-covariant.

For $\mathcal O=\LOCC,\Cov_G$, or $\LOCC_G$, a rate $r\geq0$ is achievable if there exists a sequence of channels $\mathcal N_n\in\mathcal O$ from $(AB)^{\otimes n}$ to $(A'B')^{\otimes\lfloor rn\rfloor}$ such that
\begin{align}
    \lim_{n\to\infty}
    \mathrm T\left(
    \mathcal N_n(\psi^{\otimes n}),
    \phi^{\otimes\lfloor rn\rfloor}
    \right)=0.
    \label{eq:locc-achievability}
\end{align}
The optimal conversion rate $R_{\mathcal O}(\psi\to\phi)$ is the supremum of achievable rates. 

For $E(\phi)>0$, the standard pure-state conversion theorem~\cite{bennett1996concentrating} gives $R_{\LOCC}(\psi\to\phi)=E(\psi)/E(\phi)$; for a product target, the rate is infinite.
We now establish the optimal asymptotic conversion rate under $G$-covariant LOCC.

\begin{theorem}[Minimum-rate formula for $G$-covariant LOCC]
\label{thm:locc-rate}
    Let $\psi$ and $\phi$ be pure states on finite-dimensional bipartite systems $AB$ and $A'B'$, respectively. Let $G$ be a compact Lie group with continuous projective unitary representations $U_A(g),U_B(g),U'_A(g)$, and $U'_B(g)$ on the respective local systems. If $E(\psi)>0$, then
    \begin{align}
        &R_{\LOCC_G}(\psi\to\phi)=\min\{R_{\LOCC}(\psi\to\phi),R_{\Cov_G}(\psi\to\phi)\}.
        \label{eq:locc-main-theorem}
    \end{align}
\end{theorem}

When $E(\psi)=0$ and $E(\phi)>0$, the entanglement upper bound immediately implies that $R_{\LOCC_G}(\psi\to\phi)=0$.
When $E(\psi)=E(\phi)=0$, however, the conversion rate under $G$-covariant LOCC can be strictly smaller than the minimum of the conversion rates under LOCC and $G$-covariant operations, as we show in Proposition~\ref{prop:locc-product-obstruction}.

The upper bound follows from $\LOCC_G\subset\LOCC$ and $\LOCC_G\subset\Cov_G$.
The key idea of the achievability proof is to separate almost all the entanglement from the degrees of freedom that retain the information about the group orbit.
We construct a single LOCC channel that approximately converts $\psi_g^{\otimes n}$ into $\phi_g^{\otimes m}$ uniformly over $g\in G$, where $\psi_g:=\mathcal U_g(\psi)$ and $\phi_g:=\mathcal U'_g(\phi)$.
The construction proceeds through the following lemmas.
Lemma~\ref{lem:locc-typical} produces comparison states with a common maximally entangled factor.
Lemma~\ref{lem:locc-transfer} transfers the remaining group-orbit information to compressed systems using local unitaries, and Lemmas~\ref{lem:locc-separation} and~\ref{lem:locc-reconstruction} give local compression and reconstruction.
Lemma~\ref{lem:locc-simulation} implements channels on the compressed systems by LOCC with a sublinear consumption of entanglement.
The remaining entanglement enables reconstruction of the target states, and averaging the resulting protocol over $G$ imposes exact covariance.

\subsection{Typical approximation}\label{sec:locc-typical}

We first construct comparison states that approximate the entire group orbit while admitting a common maximally entangled factor in every retained Schur block. 
We fix a bipartite pure state $\omega=\proj{\omega}$ and write $d_X:=\dim\HH_X$ for $X=A,B$.
For $g\in G$, we define
\begin{align}
    &\ket{\omega_g}:=U(g)\ket\omega,
    \label{eq:locc-generic-orbit-vector}\\
    &\omega_g:=\proj{\omega_g}=\mathcal U_g(\omega).
    \label{eq:locc-generic-orbit-state}
\end{align}
For each party, we consider the Schur--Weyl decomposition
\begin{align}
    &\HH_X^{\otimes n}
    \simeq\bigoplus_{\lambda\in Y_{n,d_X}}
    \QQ_{X,n,\lambda}\otimes\MM_{X,n,\lambda},
    \label{eq:locc-schur}\\
    &Y_{n,d_X}
    :=\left\{\lambda\in\mathbb Z_{\geq0}^{d_X}\,\middle|\,
    \lambda_1\geq\cdots\geq\lambda_{d_X},\
    \sum_{i=1}^{d_X}\lambda_i=n\right\}.
    \label{eq:locc-partitions}
\end{align}
The local group representation is given by
\begin{align}
    &U_X(g)^{\otimes n}
    =\bigoplus_{\lambda\in Y_{n,d_X}}
    U_{X,n,\lambda}(g)\otimes I_{\MM_{X,n,\lambda}}.
    \label{eq:locc-schur-group}
\end{align}

The sets $Y_{n,d_X}$ consist of partitions of $n$ with at most $d_X$ nonzero parts; when comparing labels for different local dimensions, missing parts of a partition are understood to be zero.
For each label occurring in both local decompositions, the multiplicity spaces carry equivalent irreducible representations of the symmetric group, so their dimensions coincide:
\begin{align}
    &d_{n,\lambda}:=\dim\MM_{A,n,\lambda}
    =\dim\MM_{B,n,\lambda}.
    \label{eq:locc-multiplicity-dimension}
\end{align}
We denote the canonical block inclusions for $X=A,B$ by $J_{X,n,\lambda}:\QQ_{X,n,\lambda}\otimes\MM_{X,n,\lambda}\to\HH_X^{\otimes n}$.
We write $J_{n,\lambda}$ for the inclusion induced by $J_{A,n,\lambda}$ and $J_{B,n,\lambda}$, with the representation factors and multiplicity factors regrouped.

For arbitrary Schmidt rank $D$, we define the maximally entangled vector and state by
\begin{align}
    &\ket{\Phi_D}:=\frac1{\sqrt D}\sum_{a=1}^{D}\ket a\otimes\ket a,
    \label{eq:locc-maximally-entangled-vector}\\
    &\Phi_D:=\proj{\Phi_D}.
    \label{eq:locc-currency}
\end{align}
In particular, $E(\Phi_D)=\ln(D)$.

With compatible choices of the multiplicity bases, by using the pure-state Schur decomposition in Lemma~1 of Ref.~\cite{matsumoto2007universal} (see also Eq.~(6.25) of Ref.~\cite{harrow2005applications}), we obtain

\begin{align}
    &\ket{\omega_g}^{\otimes n}
    =\sum_{\lambda:p_{n,\lambda}>0}\sqrt{p_{n,\lambda}}\,
    J_{n,\lambda}\!\left(\ket{\xi_{n,\lambda,g}}\otimes
    \ket{\Phi_{d_{n,\lambda}}}\right),
    \label{eq:locc-pure-schur}\\
    &\ket{\xi_{n,\lambda,g}}
    =\bigl(U_{A,n,\lambda}(g)\otimes
    U_{B,n,\lambda}(g)\bigr)\ket{\xi_{n,\lambda}}.
    \label{eq:locc-representation-orbit}
\end{align}
Here $\ket{\xi_{n,\lambda}}$ is normalized in $\QQ_{A,n,\lambda}\otimes\QQ_{B,n,\lambda}$, and $p_{n,\lambda}$ are the Schur-label probabilities of $\omega_A^{\otimes n}$, independent of $g$.
The superposition between the Schur blocks is retained.

Coherent entanglement concentration has also been studied in Ref.~\cite{blumekohout2014streaming}.
The construction below chooses a common entanglement rank in every retained block and controls the dimension of the remaining systems for the subsequent conversion.

We retain only typical Schur labels and adjust each retained multiplicity dimension to an integer multiple of a common entanglement rank.
We set $d:=\max\{d_A,d_B\}$ and write $p$ for the ordered Schmidt probability vector of $\omega$, with missing entries taken as zero.
We fix $\alpha\in(1/2,1)$ and define
\begin{align}
    &\Lambda_n:=\left\{\lambda:p_{n,\lambda}>0,\ \left\|\frac{\lambda}{n}-p\right\|_1\leq n^{\alpha-1}\right\}.
    \label{eq:locc-typical-labels}
\end{align}
For $n$ with $\Lambda_n\neq\varnothing$, we introduce the comparison states
\begin{align}
    &\ket{\widetilde\omega_{n,g}}
    :=\sum_{\lambda\in\Lambda_n}\sqrt{\widetilde p_{n,\lambda}}\,
    J_{n,\lambda}\!\left(\ket{\xi_{n,\lambda,g}}\otimes
    \ket{\Phi_{L_nq_{n,\lambda}}}\right),
    \label{eq:locc-approximate-vector}\\
    &\widetilde\omega_{n,g}:=\proj{\widetilde\omega_{n,g}}.
    \label{eq:locc-approximate-state}
\end{align}
Here the common entanglement rank $L_n$, residual ranks $q_{n,\lambda}$, normalization factor $Z_n$, and adjusted weights $\widetilde p_{n,\lambda}$ are given by
\begin{align}
    &L_n:=\max\left\{1,\left\lfloor \ee^{-n^\alpha}\min_{\lambda\in\Lambda_n}d_{n,\lambda}\right\rfloor\right\},
    \label{eq:locc-common-rank}\\
    &q_{n,\lambda}:=\left\lfloor\frac{d_{n,\lambda}}{L_n}\right\rfloor,
    \label{eq:locc-residual-rank}\\
    &Z_n:=\sum_{\lambda\in\Lambda_n}
    p_{n,\lambda}\frac{L_nq_{n,\lambda}}{d_{n,\lambda}},
    \label{eq:locc-normalization-factor}\\
    &\widetilde p_{n,\lambda}:=\frac{p_{n,\lambda}L_nq_{n,\lambda}}{Z_nd_{n,\lambda}}.
    \label{eq:locc-adjusted-weights}
\end{align}
The integers $q_{n,\lambda}$ are positive because $1\leq L_n\leq\min_{\lambda\in\Lambda_n}d_{n,\lambda}$.
Within each original multiplicity space, $\ket{\Phi_{L_nq_{n,\lambda}}}$ uses the first $L_nq_{n,\lambda}$ basis vectors on each side.
Thus the comparison states are defined on the original bipartite system.

The following lemma establishes the accuracy of the approximation, the leading entanglement yield, and the subexponential residual ranks.
\begin{lemma}[Typical approximation and multiplicity adjustment]\label{lem:locc-typical}
    Let $\omega$ be a bipartite pure state on finite-dimensional systems with the continuous projective local representations specified in Subsec.~\ref{sec:locc-setting}, and let $\alpha\in(1/2,1)$.
    The set $\Lambda_n$ is nonempty for all sufficiently large $n$.
    The states and dimensions defined above satisfy
    \begin{align}
        &\lim_{n\to\infty}\sup_{g\in G}
        \mathrm T(\widetilde\omega_{n,g},\omega_g^{\otimes n})=0,
        \label{eq:locc-approximation-limit}\\
        &\lim_{n\to\infty}\frac{\ln(L_n)}{n}=E(\omega),
        \label{eq:locc-yield-limit}\\
        &\lim_{n\to\infty}
        \frac{\max_{\lambda\in\Lambda_n}\ln(q_{n,\lambda})}{n}=0.
        \label{eq:locc-residual-rank-limit}
    \end{align}
\end{lemma}

\begin{proof}
    We write $\widehat\lambda:=\lambda/n$ and
    $t_n:=\sum_{\lambda\in\Lambda_n}p_{n,\lambda}$.
    The spectral concentration estimate in Eq.~\eqref{eq:common-schur-tail} gives $t_n\to1$, so $\Lambda_n$ is nonempty for all sufficiently large $n$. We apply the common multiplicity estimate in Eq.~\eqref{eq:common-multiplicity-limit} to the Schmidt probability vector of $\omega$, padding with zero entries if needed. Since $h(p)=E(\omega)$, we have
    \begin{align}
        &\max_{\lambda\in\Lambda_n}\left|\frac{\ln(d_{n,\lambda})}{n}-E(\omega)\right|\to0.
        \label{eq:locc-entropy-typical-bound}
    \end{align}

    For the remaining estimates, write $d_n^-:=\min_{\lambda\in\Lambda_n}d_{n,\lambda}$.
    The discarded fraction in a retained multiplicity space obeys
    \begin{align}
        0\leq 1-\frac{L_nq_{n,\lambda}}{d_{n,\lambda}}
        \leq\frac{L_n-1}{d_{n,\lambda}}
        \leq\ee^{-n^\alpha}.
        \label{eq:locc-rounding-fraction}
    \end{align}
    In the second inequality, we have used
    $L_n-1\leq d_n^-\ee^{-n^\alpha}$, which also holds when $L_n=1$.
    Hence the normalization factor in Eq.~\eqref{eq:locc-normalization-factor} satisfies
    \begin{align}
        &Z_n\geq(1-\ee^{-n^\alpha})t_n\longrightarrow1.
        \label{eq:locc-normalization-limit}
    \end{align}
    By the orthogonality of the Schur blocks and the definition of the comparison states,
    \begin{align}
        &\mathrm T(\widetilde\omega_{n,g},\omega_g^{\otimes n})
        =\sqrt{1-\left|\bra{\widetilde\omega_{n,g}}\bigl(\ket{\omega_g}^{\otimes n}\bigr)\right|^2}
        =\sqrt{1-Z_n}\longrightarrow0.
        \label{eq:locc-comparison-error}
    \end{align}
    The bound is independent of $g$.

    For every positive real number $x$,
    $\max\{1,\lfloor x\rfloor\}\geq x/2$.
    Consequently,
    \begin{align}
        &\ln(d_n^-)-n^\alpha-\ln(2)
        \leq\ln(L_n)\leq\ln(d_n^-).
        \label{eq:locc-yield-sandwich}
    \end{align}
    Dividing by $n$ and using
    Eq.~\eqref{eq:locc-entropy-typical-bound} proves
    Eq.~\eqref{eq:locc-yield-limit}.
    Finally,
    \begin{align}
        0\leq\frac{\max_{\lambda\in\Lambda_n}
        \ln(q_{n,\lambda})}{n}
        \leq
        \max_{\lambda\in\Lambda_n}
        \left|\frac{\ln(d_{n,\lambda})}{n}-E(\omega)\right|
        +\left|\frac{\ln(L_n)}n-E(\omega)\right|
        \longrightarrow0.
        \label{eq:locc-residual-rank-bound}
    \end{align}
\end{proof}

\subsection{Compression and reconstruction}\label{sec:locc-separation}

We next show that the group-orbit information can be transferred to smaller systems while separating the common maximally entangled factor by local operations.
To this end, we first introduce the compressed systems and the corresponding states.
We fix $n$ such that $\Lambda_n\neq\varnothing$.
For each party $X=A,B$, we introduce a compressed system $C_{X,n}$ with Hilbert space and group representation
\begin{align}
    &\HH_{C_{X,n}}:=\bigoplus_{\lambda\in\Lambda_n}
    \left(\QQ_{X,n,\lambda}\otimes\mathbb C^{q_{n,\lambda}}\right),
    \label{eq:locc-compressed-space}\\
    &U_{C_{X,n}}(g):=\bigoplus_{\lambda\in\Lambda_n}
    U_{X,n,\lambda}(g)\otimes I_{q_{n,\lambda}}.
    \label{eq:locc-compressed-group}
\end{align}
We note that $U_{C_{X,n}}$ is a projective unitary representation, since all $U_{X,n,\lambda}$ share the same cocycle, given by the $n$th power of the cocycle of $U_X$.
We denote conjugation by $U_{C_{X,n}}(g)$ by $\mathcal U_g^{C_{X,n}}$.

We now construct states on the compressed systems by removing the common maximally entangled factor from the approximate states constructed in the preceding subsection.
We denote the canonical block inclusion by $J^C_{X,n,\lambda}:\QQ_{X,n,\lambda}\otimes\mathbb C^{q_{n,\lambda}}\to\HH_{C_{X,n}}$ and the inclusion induced by the two local inclusions, with tensor factors regrouped, by $J^C_{n,\lambda}$.
We define
\begin{align}
    &\ket{\eta_{n,\omega,g}}:=\sum_{\lambda\in\Lambda_n}
    \sqrt{\widetilde p_{n,\lambda}}\,
    J^C_{n,\lambda}\!\left(\ket{\xi_{n,\lambda,g}}\otimes
    \ket{\Phi_{q_{n,\lambda}}}\right),
    \label{eq:locc-compressed-vector}\\
    &\eta_{n,\omega,g}:=\proj{\eta_{n,\omega,g}}.
    \label{eq:locc-compressed-state}
\end{align}
We write $\eta_{n,\omega}:=\eta_{n,\omega,e}$ and $\widetilde\omega_n:=\widetilde\omega_{n,e}$ for the states at the identity element $e\in G$. By construction, these states satisfy
\begin{align}
    &\eta_{n,\omega,g}
    =\bigl(\mathcal U_g^{C_{A,n}}\otimes
    \mathcal U_g^{C_{B,n}}\bigr)(\eta_{n,\omega}).
    \label{eq:locc-compressed-orbit}
\end{align}
The compressed states retain all the information about the approximate states except for a common maximally entangled factor that is independent of $g$.
We will show that this factor can be separated and reattached by local operations.

The compressed systems are small: by Eqs.~\eqref{eq:TO-label-count} and \eqref{eq:TO-Q-dim},
\begin{align}
    \dim C_{X,n}
    &=\sum_{\lambda\in\Lambda_n}\dim\QQ_{X,n,\lambda}\,q_{n,\lambda}
    \leq(n+1)^{\frac{(d_X-1)(d_X+2)}{2}}
    \max_{\lambda\in\Lambda_n}q_{n,\lambda}.
    \label{eq:locc-compressed-dimension}
\end{align}
Together with Eq.~\eqref{eq:locc-residual-rank-limit}, this implies
\begin{align}
    &\lim_{n\to\infty}\frac{\ln(\dim C_{X,n})}{n}=0
    \qquad\text{for }X=A,B.
    \label{eq:locc-compressed-dimension-limit}
\end{align}

To separate the maximally entangled factor, we construct local unitaries transferring the remaining degrees of freedom to the compressed systems.
We choose arbitrary unit vectors $\ket{c_{X,0}}\in\HH_{C_{X,n}}$ and local isometries $\iota_{X,n}:\mathbb C^{L_n}\to\HH_X^{\otimes n}$.
Such isometries exist since $L_n\leq\dim\HH_X^{\otimes n}$.
Writing $\ket{r_{X,a}}:=\iota_{X,n}\ket a$, define
\begin{align}
    &\ket{\Phi_{L_n}^{\mathrm{res}}}
    :=(\iota_{A,n}\otimes\iota_{B,n})\ket{\Phi_{L_n}}
    =\frac1{\sqrt{L_n}}\sum_{a=1}^{L_n}
    \ket{r_{A,a}}\otimes\ket{r_{B,a}}.
    \label{eq:locc-residual-resource}
\end{align}
The isometries and the resource state are independent of $g$.
For fixed orthonormal bases of the representation spaces, let $\ket{\lambda,u,j}_X$ denote the original Schur basis and $\ket{\lambda,u,b}_{C_{X,n}}$ the compressed basis.

The following lemma separates the common maximally entangled factor and transfers the remaining degrees of freedom by local unitaries.
\begin{lemma}[Local-unitary transfer to external compression systems]\label{lem:locc-transfer}
    There exist local unitaries $V_{X,n}$ on $\HH_X^{\otimes n}\otimes\HH_{C_{X,n}}$, for $X=A,B$, satisfying
    \begin{align}
        &(V_{A,n}\otimes V_{B,n})
        \left(\ket{\widetilde\omega_{n,g}}\otimes
        \ket{c_{A,0}}\otimes\ket{c_{B,0}}\right)
        =\ket{\Phi_{L_n}^{\mathrm{res}}}\otimes
        \ket{\eta_{n,\omega,g}}
        \qquad\forall g\in G.
        \label{eq:locc-transfer-state}
    \end{align}
\end{lemma}

\begin{proof}
    We construct $V_{X,n}$ so that
    \begin{align}
        &V_{X,n}\left(
        \ket{\lambda,u,(a-1)q_{n,\lambda}+b}_X
        \otimes\ket{c_{X,0}}\right)
        =\ket{r_{X,a}}\otimes
        \ket{\lambda,u,b}_{C_{X,n}},
        \label{eq:locc-transfer-basis}
    \end{align}
    for $1\leq a\leq L_n$ and $1\leq b\leq q_{n,\lambda}$.
    The vectors on both sides form orthonormal families of the same size, $L_n\dim C_{X,n}$.
    This isometry between the two subspaces extends to a unitary by completing orthonormal bases.
    On a matched pair of multiplicity spaces the reindexing gives
    \begin{align}
        &\frac1{\sqrt{L_nq_{n,\lambda}}}
        \sum_{a=1}^{L_n}\sum_{b=1}^{q_{n,\lambda}}
        \ket{r_{A,a},r_{B,a}}\otimes\ket{b,b}
        =\ket{\Phi_{L_n}^{\mathrm{res}}}\otimes
        \ket{\Phi_{q_{n,\lambda}}}.
        \label{eq:locc-factorized-multiplicity}
    \end{align}
    Applying the basis action to Eq.~\eqref{eq:locc-approximate-vector} proves Eq.~\eqref{eq:locc-transfer-state}, including coherences between distinct Schur labels.
    The construction is independent of $g$.
\end{proof}

We now turn the local-unitary transfer into a channel that separates the maximally entangled factor, while allowing the compressed state to be retained on its own.
\begin{lemma}[Compression and entanglement separation by local operations]\label{lem:locc-separation}
    There exists an $\LO$ channel
    $\mathcal E_{n,\omega}:A^nB^n\to A^nB^nC_{A,n}C_{B,n}$ satisfying
    \begin{align}
        &\mathcal E_{n,\omega}(\widetilde\omega_{n,g})
        =\Phi_{L_n}^{\mathrm{res}}\otimes\eta_{n,\omega,g}
        \qquad\forall g\in G.
        \label{eq:locc-exact-separation}
    \end{align}
    The $\LO$ channel $\mathcal C_{n,\omega}:A^nB^n\to C_{A,n}C_{B,n}$ defined by
    \begin{align}
        &\mathcal C_{n,\omega}
        :=\tr_{A^nB^n}\circ\mathcal E_{n,\omega}
        \label{eq:locc-compression-map}
    \end{align}
    is CPTP on the entire original input space and satisfies
    \begin{align}
        &\mathcal C_{n,\omega}(\widetilde\omega_{n,g})
        =\eta_{n,\omega,g}\qquad\forall g\in G.
        \label{eq:locc-exact-compression}
    \end{align}
\end{lemma}

\begin{proof}
    Each party appends $\proj{c_{X,0}}$ and applies $V_{X,n}$.
    The two local channels, with their output factors grouped as $A^nB^nC_{A,n}C_{B,n}$, define $\mathcal E_{n,\omega}$.
    Equation~\eqref{eq:locc-transfer-state} gives Eq.~\eqref{eq:locc-exact-separation}.
    Partial trace gives Eq.~\eqref{eq:locc-exact-compression}; all maps are defined on their full input spaces.
\end{proof}

Conversely, the inverse local unitaries reconstruct the approximate states from the compressed states and the separated entanglement.
\begin{lemma}[Reconstruction by local operations]\label{lem:locc-reconstruction}
    There exists an $\LO$ channel
    $\mathcal F_{n,\omega}:A^nB^nC_{A,n}C_{B,n}\to A^nB^n$ such that
    \begin{align}
        &\mathcal F_{n,\omega}
        (\Phi_{L_n}^{\mathrm{res}}\otimes\eta_{n,\omega,g})
        =\widetilde\omega_{n,g}\qquad\forall g\in G.
        \label{eq:locc-exact-reconstruction}
    \end{align}
    The CPTP map $\mathcal R_{n,\omega}:C_{A,n}C_{B,n}\to A^nB^n$ defined by
    \begin{align}
        &\mathcal R_{n,\omega}(Y)
        :=\mathcal F_{n,\omega}(\Phi_{L_n}^{\mathrm{res}}\otimes Y)
        \label{eq:locc-recovery-map}
    \end{align}
    is CPTP on the entire compressed input space and satisfies
    \begin{align}
        &\mathcal R_{n,\omega}(\eta_{n,\omega,g})
        =\widetilde\omega_{n,g}\qquad\forall g\in G.
        \label{eq:locc-exact-recovery}
    \end{align}
\end{lemma}

\begin{proof}
    On each party, apply $V_{X,n}^\dag$ to $\HH_X^{\otimes n}\otimes\HH_{C_{X,n}}$ and discard $C_{X,n}$.
    We thus define a local CPTP map $\mathcal F_X:X^nC_{X,n}\to X^n$ by
    \begin{align}
        &\mathcal F_X(Z)
        :=\tr_{C_{X,n}}\left(V_{X,n}^\dag ZV_{X,n}\right).
        \label{eq:locc-local-reconstruction}
    \end{align}
    The inverse of Eq.~\eqref{eq:locc-transfer-state} establishes Eq.~\eqref{eq:locc-exact-reconstruction}, including all coherences between Schur labels.
    Appending the fixed bipartite state $\Phi_{L_n}^{\mathrm{res}}$ proves that $\mathcal R_{n,\omega}$ is CPTP and gives Eq.~\eqref{eq:locc-exact-recovery}.
    The recovery map is used only for mathematical channel composition; its physical realization is $\mathcal F_{n,\omega}$ with the entanglement supplied explicitly.
\end{proof}

\subsection{Implementation of channels on compressed systems}\label{sec:locc-simulation}

We next show that an arbitrary channel between bipartite compressed systems $C=C_AC_B$ and $C'=C'_AC'_B$ can be implemented by LOCC using entanglement. We write $d_B:=\dim C_B$ and $d'_B:=\dim C'_B$ for the dimensions of Bob's input and output compressed systems. Teleportation in both directions consumes a maximally entangled state of Schmidt rank $d_Bd'_B$, and pure-state majorization allows us to retain the remaining entanglement for reconstruction.

\begin{lemma}[Entanglement-assisted implementation of an arbitrary channel]\label{lem:locc-simulation}
    Let $C=C_AC_B$ and $C'=C'_AC'_B$ be finite-dimensional bipartite systems, and let $\Gamma:C\to C'$ be a CPTP map. Let $\Phi_L^{\mathrm{in}}$ and $\Phi_{L'}^{\mathrm{out}}$ be maximally entangled states of Schmidt ranks $L$ and $L'$, respectively, embedded in arbitrary bipartite local Hilbert spaces $R_AR_B$ and $R'_AR'_B$. For positive integers $L,L'$ satisfying $L\geq d_Bd'_BL'$, there exists an LOCC channel $\mathcal T_\Gamma:CR_AR_B\to C'R'_AR'_B$ such that
    \begin{align}
        &\mathcal T_\Gamma(Y\otimes\Phi_L^{\mathrm{in}})
        =\Gamma(Y)\otimes\Phi_{L'}^{\mathrm{out}}
        \qquad\forall Y\in\ops(\HH_C).
        \label{eq:locc-simulation-remainder}
    \end{align}
\end{lemma}

\begin{proof}
    By deterministic pure-state majorization~\cite{nielsen1999conditions}, we convert $\Phi_L^{\mathrm{in}}$ to $\Phi_{d_Bd'_BL'}$ by LOCC. Under local basis identifications, the latter state factors into $\Phi_{d_B}\otimes\Phi_{d'_B}\otimes\Phi_{L'}$. Bob teleports $C_B$ to Alice using $\Phi_{d_B}$, Alice implements $\Gamma$ locally, and Alice teleports $C'_B$ to Bob using $\Phi_{d'_B}$~\cite{bennett1993teleporting,werner2001teleportation}. We transfer the remaining maximally entangled state to the local subspaces supporting $\Phi_{L'}^{\mathrm{out}}$. The composition of these operations defines the required LOCC channel $\mathcal T_\Gamma$ and establishes Eq.~\eqref{eq:locc-simulation-remainder}.
\end{proof}

\subsection{Proof of the optimal conversion rate}\label{sec:locc-main}

We are now ready to prove the main result on the asymptotic conversion rate under \(G\)-covariant LOCC. 
For convenience, we restate the theorem below.

\begin{theoremrestatement}{thm:locc-rate}
    Let $\psi$ and $\phi$ be pure states on finite-dimensional bipartite systems $AB$ and $A'B'$, respectively. Let $G$ be a compact Lie group with continuous projective unitary representations $U_A(g),U_B(g),U'_A(g)$, and $U'_B(g)$ on the respective local systems. If $E(\psi)>0$, then
    \begin{align*}
        &R_{\LOCC_G}(\psi\to\phi)=\min\{R_{\LOCC}(\psi\to\phi),R_{\Cov_G}(\psi\to\phi)\}.
        \tag{\ref{eq:locc-main-theorem}}
    \end{align*}
\end{theoremrestatement}

\begin{proof}
    The inclusion $\LOCC_G\subset\LOCC\cap\Cov_G$ gives the upper bound. If the right-hand side of Eq.~\eqref{eq:locc-main-theorem} is zero, the upper bound suffices. To prove achievability, we choose a finite rate satisfying
    \begin{align}
        &0<r<\min\{R_{\LOCC}(\psi\to\phi),R_{\Cov_G}(\psi\to\phi)\}.
        \label{eq:locc-rate-margin}
    \end{align}
    We set $m=\lfloor rn\rfloor$ and make the state dependence explicit by writing $L_{n,\omega}$, $C_{X,n,\omega}$, and $\eta_{n,\omega,g}$ for the constructions in Subsecs.~\ref{sec:locc-typical} and~\ref{sec:locc-separation}.

    We first transfer a covariant conversion to the compressed systems. By the definition of the optimal conversion rate and by discarding surplus copies, there exist channels $\mathcal L_n\in\Cov_G$ satisfying
    \begin{align}
        &\sup_{g\in G}\mathrm T(\mathcal L_n(\psi_g^{\otimes n}),\phi_g^{\otimes m})
        =\mathrm T(\mathcal L_n(\psi^{\otimes n}),\phi^{\otimes m})\to0.
        \label{eq:locc-original-orbit-error}
    \end{align}
    We define a CPTP map $\Gamma_n:C_{A,n,\psi}C_{B,n,\psi}\to C_{A,m,\phi}C_{B,m,\phi}$ by
    \begin{align}
        &\Gamma_n:=\mathcal C_{m,\phi}\circ\mathcal L_n\circ\mathcal R_{n,\psi}.
        \label{eq:locc-compressed-channel}
    \end{align}
    The exact compression and recovery identities in Lemmas~\ref{lem:locc-separation} and~\ref{lem:locc-reconstruction}, contractivity, and the triangle inequality give
    {\color{black}
\begin{align}
    &\sup_{g\in G}\mathrm T(\Gamma_n(\eta_{n,\psi,g}),\eta_{m,\phi,g}) \leq\mathrm T(\widetilde\psi_n,\psi^{\otimes n}) +\mathrm T(\mathcal L_n(\psi^{\otimes n}),\phi^{\otimes m}) +\mathrm T(\widetilde\phi_m,\phi^{\otimes m})\to0.
    \label{eq:locc-compressed-error}
\end{align}
}

    We next show that the extracted entanglement suffices to implement $\Gamma_n$ and reconstruct the target. By Eqs.~\eqref{eq:locc-yield-limit} and~\eqref{eq:locc-compressed-dimension-limit},
    {\color{black}
\begin{align}
    &\lim_{n\to\infty}\frac{1}{n}\bigl(\ln(L_{n,\psi})-\ln(L_{m,\phi}) -\ln(\dim C_{B,n,\psi})-\ln(\dim C_{B,m,\phi})\bigr) =E(\psi)-rE(\phi)>0.
    \label{eq:locc-resource-balance}
\end{align}
}
    Hence $L_{n,\psi}\geq L_{m,\phi}(\dim C_{B,n,\psi})(\dim C_{B,m,\phi})$ for all sufficiently large $n$, and Lemma~\ref{lem:locc-simulation} applies.

    We compose the LO separation, the LOCC implementation of $\Gamma_n$, and the LO reconstruction to define an LOCC channel $\mathcal P_n$. On the comparison states, the first two stages act as
    \begin{align}
        \widetilde\psi_{n,g}
        &\xrightarrow{\mathcal E_{n,\psi}}\Phi_{L_{n,\psi}}^{\mathrm{res}}\otimes\eta_{n,\psi,g}
        \xrightarrow{\mathcal T_{\Gamma_n}}\Gamma_n(\eta_{n,\psi,g})\otimes\Phi_{L_{m,\phi}}^{\mathrm{res}}.
        \label{eq:locc-physical-protocol}
    \end{align}
    Reconstruction is exact on $\Phi_{L_{m,\phi}}^{\mathrm{res}}\otimes\eta_{m,\phi,g}$. By contractivity and Eq.~\eqref{eq:locc-compressed-error},
    {\color{black}
\begin{align}
    &\sup_{g\in G}\mathrm T(\mathcal P_n(\psi_g^{\otimes n}),\phi_g^{\otimes m}) \leq\mathrm T(\widetilde\psi_n,\psi^{\otimes n}) +\sup_{g\in G}\mathrm T(\Gamma_n(\eta_{n,\psi,g}),\eta_{m,\phi,g}) +\mathrm T(\widetilde\phi_m,\phi^{\otimes m})\to0.
    \label{eq:locc-total-error}
\end{align}
}

    Finally, we impose covariance on the overall protocol. By Lemma~\ref{lem:TO-twirling}, the channel
    \begin{align}
        &\overline{\mathcal P}_n:=\int_G\mathcal U'_{g^{-1},m}\circ\mathcal P_n\circ\mathcal U_{g,n}\,dg
        \label{eq:locc-final-average}
    \end{align}
    belongs to $\LOCC_G$, where $\mathcal U_{g,n}$ and $\mathcal U'_{g,m}$ denote conjugations on the input and output tensor powers. Convexity and unitary invariance of trace distance give
    \begin{align}
        &\mathrm T(\overline{\mathcal P}_n(\psi^{\otimes n}),\phi^{\otimes m})
        \leq\sup_{g\in G}\mathrm T(\mathcal P_n(\psi_g^{\otimes n}),\phi_g^{\otimes m})\to0.
        \label{eq:locc-final-error}
    \end{align}
    For the finitely many remaining copy numbers, we use local replacement by maximally mixed states. This proves achievability of every finite positive rate strictly below the right-hand side of Eq.~\eqref{eq:locc-main-theorem}.
\end{proof}

\subsection{Necessity of positive input entanglement}\label{sec:locc-zero}

The state approximation and LO compression and reconstruction also hold for product states.
The positive-input assumption enters Eq.~\eqref{eq:locc-resource-balance}, which supplies the entanglement needed to implement a general channel between the two compressed parties.
The following proposition shows that transferring a pure-state orbit that varies along a continuous one-parameter subgroup from Alice to Bob gives an obstruction when that entanglement is absent.

\begin{proposition}[Transferring a continuous local orbit]\label{prop:locc-product-obstruction}
    Let $V$ be a finite-dimensional, possibly projective, unitary representation of a compact Lie group $G$, with continuous conjugation action.
    Suppose that the orbit of a pure state $\chi=\proj{\chi}$ under the identity component of $G$ is nonconstant.
    We take $\HH_A=\HH_{B'}=\HH$, carrying $V$, and one-dimensional systems $\HH_B=\HH_{A'}=\mathbb C\ket0$, carrying the trivial representation.
    We define
    \begin{align}
        &\ket\psi:=\ket\chi_A\ket0_B,
        \label{eq:locc-product-example}\\
        &\ket\phi:=\ket0_{A'}\ket\chi_{B'}.
        \label{eq:locc-product-target}
    \end{align}
    Then $E(\psi)=E(\phi)=0$, whereas
    \begin{align}
        &R_{\Cov_G}(\psi\to\phi)\geq1,
        \label{eq:locc-product-covariant-rate}\\
        &R_{\LOCC}(\psi\to\phi)=\infty,
        \label{eq:locc-product-unconstrained-rate}\\
        &R_{\LOCC_G}(\psi\to\phi)=0.
        \label{eq:locc-product-rate-separation}
    \end{align}
\end{proposition}

\begin{proof}
    The isometry $\ket a_A\ket0_B\mapsto\ket0_{A'}\ket a_{B'}$ transfers the state exactly and intertwines the input and output representations, proving Eq.~\eqref{eq:locc-product-covariant-rate}.
    Without covariance, Bob can prepare any number of target copies locally, proving Eq.~\eqref{eq:locc-product-unconstrained-rate}.
    We prove the obstruction under covariant LOCC using a two-state bound for entanglement-breaking channels.

    Let $a_0,a_1$ and $b_0,b_1$ be pure input and target states, respectively, and let $\mathcal M$ be an entanglement-breaking channel.
    By Theorem~4 of Ref.~\cite{horodecki2003entanglement}, we can write
    \begin{align}
        &\mathcal M(X)=\sum_x\tr(M_xX)\tau_x,
        \label{eq:locc-measure-prepare}
    \end{align}
    where $\{M_x\}_x$ is a POVM and $\tau_x$ are states.
    We write $p_i(x):=\tr(M_xa_i)$, $f_i(x):=\tr(b_i\tau_x)$, and $s_b:=|\braket{b_0|b_1}|$.
    Since the largest eigenvalue of $b_0+b_1$ is $1+s_b$, we have $f_0(x)+f_1(x)\leq1+s_b$.
    The target-state test and $\epsilon:=\max_{i=0,1}\mathrm T(\mathcal M(a_i),b_i)$ therefore give
    \begin{align}
        &2\epsilon\geq\sum_{i,x}p_i(x)\bigl(1-f_i(x)\bigr)\geq(1-s_b)\sum_x\min\{p_0(x),p_1(x)\}.
        \label{eq:locc-eb-error-sum}
    \end{align}
    Contractivity of trace distance under the measurement implies
    \begin{align}
        &\sum_x\min\{p_0(x),p_1(x)\}\geq1-\mathrm T(a_0,a_1)=1-\sqrt{1-|\braket{a_0|a_1}|^2}.
        \label{eq:locc-eb-classical-overlap}
    \end{align}
    Combining these inequalities yields
    \begin{align}
        &\epsilon\geq\frac{1-|\braket{b_0|b_1}|}{2}\left(1-\sqrt{1-|\braket{a_0|a_1}|^2}\right).
        \label{eq:locc-eb-two-state-bound}
    \end{align}

    We now consider a channel $\mathcal N_n\in\LOCC_G$ from $n$ input copies to $m$ output copies and define
    \begin{align}
        &\epsilon_n:=\mathrm T\bigl(\mathcal N_n(\psi^{\otimes n}),\phi^{\otimes m}\bigr).
        \label{eq:locc-product-conversion-error}
    \end{align}
    Fixing Bob's input to $\proj0^{\otimes n}$ and discarding Alice's output defines a channel $\mathcal M_n$ from $A^{\otimes n}$ to $(B')^{\otimes m}$.
    This channel is entanglement breaking: for any reference system $R$, its input is separable across $RA^{\otimes n}:B^{\otimes n}$, and LOCC followed by discarding Alice's output preserves separability across $R:(B')^{\otimes m}$.
    The same argument applies to limits of LOCC protocols, so no finite-round restriction is needed.

    By the nonconstant-orbit assumption, there is a one-parameter subgroup $g_t$ whose conjugation action has a Hermitian generator $K$ with
    \begin{align}
        &\chi_t:=V(g_t)\chi V(g_t)^\dagger=\ee^{-itK}\chi\ee^{itK},
        \label{eq:locc-product-continuous-orbit}\\
        &v:=\Var_\chi(K)>0.
        \label{eq:locc-product-generator-variance}
    \end{align}
    If every such variance vanished, all one-parameter subgroups, and hence the identity component, would fix $\chi$.
    Such a generator exists also for projective representations because the restriction of the continuous conjugation action to a one-parameter subgroup has a unitary lift on $\mathbb R$.
    Covariance of $\mathcal N_n$ and contractivity under partial trace imply
    \begin{align}
        &\mathrm T\bigl(\mathcal M_n(\chi_t^{\otimes n}),\chi_t^{\otimes m}\bigr)\leq\epsilon_n
        \qquad\forall t\in\mathbb R.
        \label{eq:locc-product-orbit-error}
    \end{align}
    We define $h(t):=|\bra\chi\ee^{-itK}\ket\chi|$.
    Applying Eq.~\eqref{eq:locc-eb-two-state-bound} to the orbit points at $0$ and $t$ gives
    \begin{align}
        &\epsilon_n\geq\frac{1-h(t)^m}{2}\left(1-\sqrt{1-h(t)^{2n}}\right).
        \label{eq:locc-product-error-lower-bound}
    \end{align}
    The variance fixes the local overlap through
    \begin{align}
        &\lim_{t\to0}\frac{1-h(t)^2}{t^2}=v.
        \label{eq:locc-product-local-overlap}
    \end{align}
    For any fixed $r>0$, we take $m=\lfloor rn\rfloor$ and $t_n=1/\sqrt n$.
    Then $h(t_n)^{2n}\to\ee^{-v}$ and $h(t_n)^m\to\ee^{-\frac{rv}{2}}$, so
    \begin{align}
        &\liminf_{n\to\infty}\epsilon_n\geq\frac{1-\ee^{-\frac{rv}{2}}}2\left(1-\sqrt{1-\ee^{-v}}\right)>0.
        \label{eq:locc-product-asymptotic-error}
    \end{align}
    Thus no positive rate is achievable under $G$-covariant LOCC.
\end{proof}

Proposition~\ref{prop:locc-product-obstruction} shows that the minimum of the two unrestricted constituent rates need not be achievable when both states are product states.
Its hypothesis requires a state orbit that is nonconstant under the identity component; a continuous group parameter alone does not suffice when that component fixes the state.
Such counterexamples exist for every positive-dimensional compact Lie group.
Indeed, choose a faithful finite-dimensional ordinary unitary representation $W$ and enlarge it to $V=1\oplus W$.
A nonzero Lie algebra generator of $W$ has an eigenvector $\ket z$ with a nonzero eigenvalue $\kappa$.
The state $\ket\chi=(\ket0+\ket z)/\sqrt2$ then has variance $\kappa^2/4>0$ for the corresponding generator of $V$.

In particular, for $G=U(1)$, the qubit representation $V(\theta)=\proj0+\ee^{-i\theta}\proj1$ and $\ket\chi=\ket+=(\ket0+\ket1)/\sqrt2$ give $\ket\psi=\ket+_A\ket0_B$ and $\ket\phi=\ket0_A\ket+_B$, with $v=1/4$.
For a finite group, discrimination of the finitely many distinct orbit states followed by local preparation and group averaging gives an unbounded rate for this transfer construction.

\subsection{Explicit expression for the conversion rate}
\label{sec:locc-qgt}

We now combine Theorem~\ref{thm:locc-rate} with the result of Ref.~\cite{yamaguchi2026pure} to express the conversion rate in terms of the quantum geometric tensors and the symmetry subgroups.
In this subsection, the local representations are ordinary continuous unitary representations.
To apply Ref.~\cite{yamaguchi2026pure}, we first introduce these two quantities.

First, we define the pure-state quantum geometric tensors of the input and output states.
We choose a real basis $\{e_a\}_{a=1}^{\dim G}$ of the Lie algebra of $G$.
Let $X_{A,a},X_{B,a}$ and $X'_{A,a},X'_{B,a}$ be the corresponding Hermitian generators, with $U_A(\exp(te_a))=\exp(-itX_{A,a})$ and the analogous conventions for the other representations.
The generators of the joint input and output representations are
\begin{align}
    &J_a:=X_{A,a}\otimes I_B+I_A\otimes X_{B,a},
    \label{eq:locc-qgt-input-generators}\\
    &J'_a:=X'_{A,a}\otimes I_{B'}+I_{A'}\otimes X'_{B,a}.
    \label{eq:locc-qgt-output-generators}
\end{align}
The corresponding tensors are
\begin{align}
    &(Q_\psi)_{ab}:=\tr(\psi J_aJ_b)-\tr(\psi J_a)\tr(\psi J_b),
    \label{eq:locc-qgt-input}\\
    &(Q_\phi)_{ab}:=\tr(\phi J'_aJ'_b)-\tr(\phi J'_a)\tr(\phi J'_b).
    \label{eq:locc-qgt-output}
\end{align}
Both are complex Hermitian positive-semidefinite matrices.

Second, we define the symmetry subgroups of the two states by
\begin{align}
    &\Sym_G(\psi):=\{g\in G\mid U(g)\psi U(g)^\dag=\psi\},
    \label{eq:locc-qgt-input-symmetry}\\
    &\Sym_G(\phi):=\{g\in G\mid U'(g)\phi U'(g)^\dag=\phi\}.
    \label{eq:locc-qgt-output-symmetry}
\end{align}

By Ref.~\cite{yamaguchi2026pure}, if $\Sym_G(\psi)\subset\Sym_G(\phi)$, the conversion rate under covariance alone is
\begin{align}
    &R_{\Cov_G}(\psi\to\phi)=\sup\{r\geq0\mid Q_\psi\succeq rQ_\phi\}.
    \label{eq:locc-qgt-covariant-rate}
\end{align}
Otherwise, the rate is zero. Here, $\succeq$ denotes the positive-semidefinite order.

Combining Theorem~\ref{thm:locc-rate} with Eq.~\eqref{eq:locc-qgt-covariant-rate}, we obtain the following corollary.
\begin{corollary}[Pure-state LOCC rate from the quantum geometric tensor]\label{cor:locc-qgt}
    Under the assumptions of Theorem~\ref{thm:locc-rate}, suppose that the local representations are ordinary unitary representations. If $\Sym_G(\psi)\subset\Sym_G(\phi)$, then
    \begin{align}
        &R_{\LOCC_G}(\psi\to\phi)=\sup\{r\geq0\mid E(\psi)\geq rE(\phi),\ Q_\psi\succeq rQ_\phi\}.
        \label{eq:locc-qgt-rate}
    \end{align}
    Otherwise, $R_{\LOCC_G}(\psi\to\phi)=0$.
\end{corollary}

Corollary~\ref{cor:locc-qgt} is consistent with the asymptotic conversion law for bipartite pure states under a particle-number superselection rule studied in Ref.~\cite{schuch2004nonlocal}.
In that setting, the relevant one-parameter QGT reduces, up to normalization, to the variance of the local particle number, so the entanglement entropy and particle-number variance constrain the rate when the symmetry-subgroup inclusion holds.
The operation classes are different: Ref.~\cite{schuch2004nonlocal} constrains individual local operations, whereas we impose covariance on the overall LOCC channel.

\section{Symmetry-constrained quantum thermodynamics}\label{sec:thermodynamics}

This section establishes the optimal conversion rates for thermal operations and Gibbs-preserving operations under $G$ covariance.
The thermal proof follows the same sequence as the entanglement proof in \secname{sec:entanglement}: typical approximation, compression and reconstruction, implementation of channels on compressed systems, and rate achievability.

\subsection{Setup and main result}\label{sec:TO-setting}

Let $\rho$ and $\sigma$ be states on finite-dimensional Hilbert spaces $\HH$ and $\HH'$ with Hamiltonians $H$ and $H'$, respectively.
We fix an inverse temperature $\beta>0$ and use units with $\hbar=1$.
We first introduce the thermodynamic setting and operation classes. The Gibbs states are
\begin{align}
    &\gamma:=\frac{\ee^{-\beta H}}{\tr(\ee^{-\beta H})},
    \label{eq:TO-gamma}\\
    &\gamma':=\frac{\ee^{-\beta H'}}{\tr(\ee^{-\beta H'})}.
    \label{eq:TO-gamma-prime}
\end{align}
We define a thermal operation (TO) as a channel obtained by adding finite-dimensional Gibbs states, applying a unitary that commutes with the total Hamiltonian, and discarding subsystems.
For potentially different input and output systems $A$ and $B$, such an operation can be written as
\begin{align}
    &\mathcal N(X):=\tr_{AE}\!\left(U(X\otimes\gamma_B\otimes\gamma_E)U^\dag\right),
    \label{eq:TO-implementation}
\end{align}
where $[U,H_A+H_B+H_E]=0$ and identities on complementary tensor factors are implicit.
We allow arbitrary finite baths and approximate conversion, but require exact energy conservation; no external catalysts, phase references, or freely supplied resource states are available.

Every TO preserves Gibbs states and is covariant under time translations.
Accordingly, a Gibbs-preserving operation (GP) is a CPTP map $\mathcal E$ satisfying $\mathcal E(\gamma)=\gamma'$, while a time-translation covariant operation (TC) is a CPTP map satisfying
\begin{align}
    &\mathcal E(\ee^{-itH}X\ee^{itH})
    =\ee^{-itH'}\mathcal E(X)\ee^{itH'}\qquad\forall t\in\mathbb R.
    \label{eq:TO-covariance}
\end{align}
Thus $\TO\subset\GP\cap\TC$.

As in \subsecname{sec:locc-setting}, we consider asymptotic conversion rates, now with the tensor-power Hamiltonians and the appropriate input and output operation classes.
For $D_\sigma>0$, the known GP conversion theorem \cite{wang2019resource,buscemi2019information} gives
\begin{align}
    &R_{\GP}(\rho\to\sigma)=\frac{D_\rho}{D_\sigma},
    \label{eq:GP-unrestricted-rate}
\end{align}
where $D_\rho:=D(\rho\Vert\gamma)$ and $D_\sigma:=D(\sigma\Vert\gamma')$, with $D(\omega\Vert\tau):=\tr\left(\omega(\ln(\omega)-\ln(\tau))\right)$.
The relative entropy to equilibrium equals the dimensionless free-energy difference:
\begin{align}
    &D(\omega\Vert\gamma)=\beta(F(\omega)-F(\gamma)),
    \label{eq:TO-free-energy}
\end{align}
where $F(\omega):=\tr(H\omega)-\beta^{-1}S(\omega)$, with the analogous definition for the output Hamiltonian.
We refer to $D_\rho$ and $D_\sigma$ as the free-energy quantities below.
For $\sigma=\gamma'$, the GP rate is infinite, since Gibbs states can be prepared freely. The Gibbs states are full rank, and the GP rate holds without a commutativity or rank assumption on the input or target states.
The result follows by applying the pair-conversion theorem in Sec.~III.E, Eq.~(62), of Ref.~\cite{wang2019resource} to $(\rho,\gamma)$ and $(\sigma,\gamma')$ with the Gibbs state mapped exactly.
We impose no rationality condition on the energy gaps.

We now introduce the additional symmetry constraint.
Let $G$ be a compact Lie group with finite-dimensional continuous projective unitary representations $U(g)$ on $\HH$ and $U'(g)$ on $\HH'$, satisfying
\begin{align}
    &[U(g),H]=0\qquad\forall g\in G,
    \label{eq:TO-G-commute-input}\\
    &[U'(g),H']=0\qquad\forall g\in G.
    \label{eq:TO-G-commute-output}
\end{align}
The input and output representations and their cocycles need not coincide.
We write $\mathcal U_g$ and $\mathcal U'_g$ for the corresponding conjugation actions, and let $\Cov_G$ denote the class of channels covariant under these actions, as in \subsecname{sec:locc-setting}.
For tensor powers, we use the additive Hamiltonians $H^{(n)}:=\sum_{i=1}^nH_i$ and $H'^{(m)}:=\sum_{j=1}^mH'_j$, where the subscripts denote the copy on which the Hamiltonian acts, together with the representations $U(g)^{\otimes n}$ and $U'(g)^{\otimes m}$, respectively.
We define
\begin{align}
    &\TO_G:=\TO\cap\Cov_G,
    \label{eq:TO-symmetric-class}\\
    &\TC_G:=\TC\cap\Cov_G,
    \label{eq:TO-joint-covariance-class}\\
    &\GP_G:=\GP\cap\Cov_G.
    \label{eq:GP-symmetric-class}
\end{align}
The additional symmetry is imposed on the overall channel, not on each step of a thermal implementation.
Consequently, $\TO_G\subset\GP$ and $\TO_G\subset\TC_G$ give two upper bounds on the conversion rate.
Our first result shows that their minimum is achievable.

\begin{theorem}[Minimum-rate formula for $G$-covariant thermal operations]
\label{thm:TO-rate}
    Let $\rho$ and $\sigma$ be states on finite-dimensional Hilbert spaces $\HH$ and $\HH'$ with Hamiltonians $H$ and $H'$, respectively. Let $G$ be a compact Lie group with continuous projective unitary representations $U(g)$ on $\HH$ and $U'(g)$ on $\HH'$, satisfying $[U(g),H]=0$ and $[U'(g),H']=0$ for every $g\in G$. At any fixed inverse temperature $\beta>0$, we have
    \begin{align}
        &R_{\TO_G}(\rho\to\sigma)=\min\{R_{\GP}(\rho\to\sigma),R_{\TC_G}(\rho\to\sigma)\}.
        \label{eq:TO-rate}
    \end{align}
\end{theorem}

For a Gibbs target, all three rates in Theorem~\ref{thm:TO-rate} are infinite. Since $\TO_G\subset\GP\cap\TC_G$, Theorem~\ref{thm:TO-rate} also implies
\begin{align}
    &R_{\GP\cap\TC_G}(\rho\to\sigma)=R_{\TO_G}(\rho\to\sigma).
    \label{eq:TO-GP-TC-collapse}
\end{align}

By taking $G$ to be the trivial group, we obtain the following corollary.
\begin{corollary}[Optimal conversion rate under thermal operations]\label{cor:ordinary-TO}
    Let $\rho$ and $\sigma$ be states on finite-dimensional systems with Hamiltonians $H$ and $H'$, respectively. At any fixed inverse temperature $\beta>0$, we have
    \begin{align}
        &R_{\TO}(\rho\to\sigma)=\min\{R_{\GP}(\rho\to\sigma),R_{\TC}(\rho\to\sigma)\}.
        \label{eq:ordinary-TO-rate}
    \end{align}
\end{corollary}
For pure states $\psi$ and $\phi$ on the same system with Hamiltonian $H$ and commensurate energy gaps, the TC conversion rate is determined by the energy variances and the time-translation symmetry subgroups~\cite{yamaguchi2026pure}. If the subgroup of $\psi$ is contained in that of $\phi$ and $\Var_\phi(H)>0$, Corollary~\ref{cor:ordinary-TO} gives
\begin{align}
    &R_{\TO}(\psi\to\phi)=\min\left\{\frac{D_\psi}{D_\phi},\frac{\Var_\psi(H)}{\Var_\phi(H)}\right\}.
    \label{eq:thermo-pure-rate}
\end{align}
If the subgroup condition fails, the rate is zero; for a stationary target, $R_{\TC}(\psi\to\phi)=\infty$. These cases recover the pure-state conversion law of Ref.~\cite{yamanouchi2026optimal}.

The key idea of the achievability proof is to separate almost all the free energy from the degrees of freedom retaining the information about the group orbit.
We construct a single thermal operation that approximately converts $\rho_g^{\otimes n}$ to $\sigma_g^{\otimes m}$ uniformly over $g\in G$, where $\rho_g:=\mathcal U_g(\rho)$ and $\sigma_g:=\mathcal U'_g(\sigma)$.
Lemma~\ref{lem:TO-typical} provides typical approximations, and Lemmas~\ref{lem:TO-transfer}--\ref{lem:TO-reconstruction} construct compression and reconstruction while separating free energy.
Lemma~\ref{lem:TO-simulation} implements a time-translation covariant channel between the compressed systems using a sublinear amount of free energy.
Together with preparation of the required initial resource and a final group average, these results establish achievability.

We also obtain the optimal conversion rate under $G$-covariant Gibbs-preserving operations, without time-translation covariance.
\begin{theorem}[Minimum-rate formula for $G$-covariant Gibbs-preserving operations]
\label{thm:GP-rate}
    Let $\rho$ and $\sigma$ be states on finite-dimensional Hilbert spaces $\HH$ and $\HH'$ with Hamiltonians $H$ and $H'$, respectively. Let $G$ be a compact Lie group with continuous projective unitary representations $U(g)$ on $\HH$ and $U'(g)$ on $\HH'$, satisfying $[U(g),H]=0$ and $[U'(g),H']=0$ for every $g\in G$. At any fixed inverse temperature $\beta>0$, we have
    \begin{align}
        &R_{\GP_G}(\rho\to\sigma)=\min\{R_{\GP}(\rho\to\sigma),R_{\Cov_G}(\rho\to\sigma)\}.
        \label{eq:GP-main-rate}
    \end{align}
\end{theorem}

For a Gibbs target, all three rates in Theorem~\ref{thm:GP-rate} are infinite. The proof follows the same strategy as for TO.
The essential difference is that an arbitrary channel, rather than a time-translation covariant channel, is implemented between the compressed systems by GP with a sublinear free-energy cost.

\subsection{Typical approximation}\label{sec:TO-typical}

We construct typical approximations in two steps. First, as in the LOCC setting, we use the Schur--Weyl decomposition to restrict the states to typical Schur labels, which allows us to control the multiplicity dimensions. Second, we additionally restrict the total energy to a typical window of width $O(n^\alpha)$, which is needed to control the energy range of the compressed systems in the subsequent thermal implementation.

We fix a state $\omega\in\states(\HH)$ and put $d=\dim\HH$.
We use the Schur--Weyl decomposition and partition set of Eqs.~\eqref{eq:locc-schur} and \eqref{eq:locc-partitions}, replacing $\HH_X,d_X$ by $\HH,d$ and suppressing the party index $X$.
Thus the Schur factors are denoted by $\QQ_{n,\lambda}$ and $\MM_{n,\lambda}$, and the labels by $Y_{n,d}$.
The group action is given by Eq.~\eqref{eq:locc-schur-group} with the same replacement.
We denote the block inclusions by $J_{n,\lambda}:\QQ_{n,\lambda}\otimes\MM_{n,\lambda}\to\HH^{\otimes n}$.

The standard Schur--Weyl estimates used below are collected in Appendix~\ref{app:common-schur}.

Since $H^{(n)}$ and $\omega^{\otimes n}$ commute with permutations, they admit the decompositions 
\begin{align}
    &H^{(n)}=\bigoplus_{\lambda\in Y_{n,d}}H_{n,\lambda}\otimes I_{\MM_{n,\lambda}},
    \label{eq:TO-schur-H}\\
    &\omega^{\otimes n} =\bigoplus_{\lambda\in Y_{n,d}}\omega_{n,\lambda}\otimes\pi_{\MM_{n,\lambda}}
    \label{eq:TO-schur-tensor-state}
\end{align}
with some $H_{n,\lambda}\in\LL(\QQ_{n,\lambda})$ and positive semidefinite operators $\omega_{n,\lambda}$ satisfying $\sum_{\lambda}\tr(\omega_{n,\lambda})=1$, where $\pi_{\MM_{n,\lambda}}$ is the maximally mixed state on $\MM_{n, \lambda}$, i.e., 
\begin{align}
    &\pi_{\MM_{n,\lambda}}:=\frac{I_{\MM_{n,\lambda}}}{\dim\MM_{n,\lambda}}.
    \label{eq:TO-schur-state}
\end{align}

The representation $U(g)$ satisfies Eq.~\eqref{eq:TO-G-commute-input}.
The output system is treated in the same way with $\HH',H',U'(g)$.
The Schur form of the group action in Eq.~\eqref{eq:locc-schur-group} and its commutation with the Hamiltonian give
\begin{align}
    &[U_{n,\lambda}(g),H_{n,\lambda}]=0.
    \label{eq:TO-schur-G-H}
\end{align}
The block-diagonal form of the tensor-power state follows from permutation invariance, and the containing subspaces used below are chosen to be invariant under time translations and $G$.

We write $p=(p_1,\ldots,p_d)$ for the eigenvalues of $\omega$ in nonincreasing order, including zeros, and $\widehat\lambda:=\lambda/n$.
We fix $\alpha\in(1/2,1)$ and $h_0>0$, and put $E_\omega:=\tr(H\omega)$.
We define the spectrally typical Schur labels and the spectral and energy projections by
\begin{align}
    &\Lambda_n^{\mathrm{sp}}:=\{\lambda\in Y_{n,d}\,|\,\|\widehat\lambda-p\|_1\leq n^{\alpha-1}\},
    \label{eq:TO-spectral-typical-labels}\\
    &\Pi_n^{\mathrm{sp}}:=\bigoplus_{\lambda\in\Lambda_n^{\mathrm{sp}}}I_{\QQ_{n,\lambda}}\otimes I_{\MM_{n,\lambda}},
    \label{eq:TO-spectral-projection}\\
    &\Pi_n^{\mathrm{en}}:=\mathbf{1}_{[nE_\omega-h_0n^\alpha,\,nE_\omega+h_0n^\alpha]}(H^{(n)})
    =\bigoplus_{\lambda\in Y_{n,d}}P_{n,\lambda}\otimes I_{\MM_{n,\lambda}}.
    \label{eq:TO-typical-projections}
\end{align}
Here the projections $P_{n,\lambda}$ are the components of $\Pi_n^{\mathrm{en}}$ in the Schur--Weyl decomposition and are defined for every $\lambda\in Y_{n,d}$; some may be zero.
Throughout this subsection, a direct sum indexed by a proper subset of $Y_{n,d}$ denotes an operator on the full space $\HH^{\otimes n}$, acting as zero on all Schur blocks omitted from the sum.
By Eq.~\eqref{eq:TO-schur-H}, the two projections commute, so we can define
\begin{align}
    &\Pi_n:=\Pi_n^{\mathrm{sp}}\Pi_n^{\mathrm{en}}
    =\bigoplus_{\lambda\in\Lambda_n^{\mathrm{sp}}}P_{n,\lambda}\otimes I_{\MM_{n,\lambda}},
    \label{eq:TO-typical-projector}\\
    &s_n:=\tr(\Pi_n\omega^{\otimes n}),
    \label{eq:TO-typical-acceptance}\\
    &\Lambda_n:=\{\lambda\in\Lambda_n^{\mathrm{sp}}\,|\,\tr(P_{n,\lambda}\omega_{n,\lambda})>0\}.
    \label{eq:TO-retained-labels}
\end{align}

For every $n$ with $s_n>0$, we define the normalized restrictions by
\begin{align}
    &\widetilde\omega_{n,\lambda}:=\frac{P_{n,\lambda}\omega_{n,\lambda}P_{n,\lambda}}{s_n}
    \qquad\forall\lambda\in\Lambda_n,
    \label{eq:TO-normalized-block-data}\\
    &\widetilde\omega_n:=\frac{\Pi_n\omega^{\otimes n}\Pi_n}{s_n}
    =\bigoplus_{\lambda\in\Lambda_n}\widetilde\omega_{n,\lambda}\otimes\pi_{\MM_{n,\lambda}}.
    \label{eq:TO-typical-state}
\end{align}
The following lemma establishes that this restriction is asymptotically faithful and controls the multiplicity dimensions and the energy width.
\begin{lemma}[Schur and energy typicality]\label{lem:TO-typical}
    Let $\omega$ be a state on a finite-dimensional system with Hamiltonian $H$ and continuous projective representation $U(g)$ of a compact Lie group $G$ commuting with $H$. Let $\alpha\in(1/2,1)$ and $h_0>0$, and let $\Pi_n,s_n,\Lambda_n$ and $\widetilde\omega_n$ be defined above. Then
    \begin{align}
        &\lim_{n\to\infty}s_n=1,
        \label{eq:TO-acceptance-limit}\\
        &\lim_{n\to\infty}\mathrm T(\widetilde\omega_n,\omega^{\otimes n})=0,
        \label{eq:TO-trace}\\
        &\lim_{n\to\infty}\max_{\lambda\in\Lambda_n}\left|\frac{\ln(\dim\MM_{n,\lambda})}{n}-S(\omega)\right|=0.
        \label{eq:TO-mult}
    \end{align}
    For every $n$ with $s_n>0$, $\Lambda_n$ is nonempty, $\widetilde\omega_n$ is a normalized state, and
    \begin{align}
        &\Pi_n\widetilde\omega_n\Pi_n=\widetilde\omega_n,
        \label{eq:TO-typical-global-support}\\
        &[\Pi_n,H^{(n)}]=0,
        \label{eq:TO-typical-time-total}\\
        &[\Pi_n,U(g)^{\otimes n}]=0\qquad\forall g\in G,
        \label{eq:TO-typical-G-total}\\
        &\spec(H^{(n)}|_{\ran\Pi_n})\subset[nE_\omega-h_0n^\alpha,nE_\omega+h_0n^\alpha].
        \label{eq:TO-typical-energy-window}
    \end{align}
\end{lemma}

\begin{proof}
    We first bound the probability of the complement of the typical subspace. Writing $p_{n,\lambda}:=\tr(\omega_{n,\lambda})$, Eq.~\eqref{eq:common-schur-tail} gives $1-\tr(\Pi_n^{\mathrm{sp}}\omega^{\otimes n})\to0$. We write $W_H:=\diam\spec H$. Measuring $H$ independently on the $n$ copies gives independent, identically distributed bounded random variables with mean $E_\omega$ and range width $W_H$. For $W_H>0$, Hoeffding's inequality gives
    \begin{align}
        &1-\tr(\Pi_n^{\mathrm{en}}\omega^{\otimes n})\leq2\exp\left(-\frac{2h_0^2}{W_H^2}n^{2\alpha-1}\right)\to0.
        \label{eq:TO-energy-tail}
    \end{align}
    If $W_H=0$, the left-hand side is zero. The union bound for the two commuting projections then yields
    \begin{align}
        &0\leq1-s_n\leq1-\tr(\Pi_n^{\mathrm{sp}}\omega^{\otimes n})+1-\tr(\Pi_n^{\mathrm{en}}\omega^{\otimes n})\to0.
    \end{align}

    For $s_n>0$, the positive retained block operators have traces summing to one, and $\Lambda_n$ is nonempty. By the normalized gentle-measurement bound (Lemma~9.4.1 of Ref.~\cite{wilde2017quantum}),
    \begin{align}
        &\mathrm T(\widetilde\omega_n,\omega^{\otimes n})\leq\sqrt{1-s_n}\to0.
        \label{eq:TO-typical-orbit-error}
    \end{align}

    The common multiplicity estimate in Eq.~\eqref{eq:common-multiplicity-limit}, together with $h(p)=S(\omega)$, proves Eq.~\eqref{eq:TO-mult}.

    Finally, Eq.~\eqref{eq:TO-typical-global-support} follows from the definition of $\widetilde\omega_n$. The Schur decompositions show that $\Pi_n^{\mathrm{sp}}$ commutes with $H^{(n)}$ and $U(g)^{\otimes n}$. The spectral projection $\Pi_n^{\mathrm{en}}$ also commutes with both operators since $[U(g),H]=0$. Their product therefore satisfies Eqs.~\eqref{eq:TO-typical-time-total} and~\eqref{eq:TO-typical-G-total}. Since $\ran\Pi_n\subseteq\ran\Pi_n^{\mathrm{en}}$, the definition of $\Pi_n^{\mathrm{en}}$ gives Eq.~\eqref{eq:TO-typical-energy-window}.
\end{proof}

\subsection{Compression and reconstruction}\label{sec:TO-separation}

We next transfer the information about the group orbit to a compressed system and separate the free energy. In the Schur decomposition of the approximate states, the multiplicity factors are maximally mixed and independent of the group parameter. It therefore suffices to retain the Schur labels and the operators on the retained representation spaces.

We fix $n$ with $s_n>0$ and retain the notation of Lemma~\ref{lem:TO-typical}.
For $g\in G$, write $\omega_g:=\mathcal U_g(\omega)=U(g)\omega U(g)^\dag$ and define
\begin{align}
    &\widetilde\omega_{n,\lambda,g}:=U_{n,\lambda}(g)\widetilde\omega_{n,\lambda}U_{n,\lambda}(g)^\dag,
    \label{eq:TO-typical-block-orbit}\\
    &\widetilde\omega_{n,g}:=\mathcal U_g^{\otimes n}(\widetilde\omega_n)
    =\bigoplus_{\lambda\in\Lambda_n}\widetilde\omega_{n,\lambda,g}\otimes\pi_{\MM_{n,\lambda}}.
    \label{eq:TO-typical-orbit-state}
\end{align}
By unitary invariance of trace distance and Eq.~\eqref{eq:TO-typical-orbit-error},
\begin{align}
    &\sup_{g\in G}\mathrm{T}(\widetilde\omega_{n,g},\omega_g^{\otimes n})
    =\mathrm{T}(\widetilde\omega_n,\omega^{\otimes n})\to0.
    \label{eq:TO-uniform-orbit-approximation}
\end{align}

The family is specified by the positive block operators $\widetilde\omega_{n,\lambda,g}$, including their traces, which we retain on the compressed system.

For each $\lambda\in\Lambda_n$, the block decomposition in Eq.~\eqref{eq:TO-typical-projector} and the commutation relations in Eqs.~\eqref{eq:TO-typical-time-total} and \eqref{eq:TO-typical-G-total} imply that $P_{n,\lambda}$ commutes with $H_{n,\lambda}$ and $U_{n,\lambda}(g)$.
The restricted spectrum of $H_{n,\lambda}$ on $\ran P_{n,\lambda}$ lies in the interval in Eq.~\eqref{eq:TO-typical-energy-window}.
From Eqs.~\eqref{eq:TO-typical-state} and \eqref{eq:TO-typical-global-support}, we find that $\widetilde\omega_{n,\lambda}$ is supported in $\ran P_{n,\lambda}$, and commutation with $U_{n,\lambda}(g)$ gives the same support inclusion for every $\widetilde\omega_{n,\lambda,g}$.

We write $A$ for the system with $\HH_A=\HH^{\otimes n}$, $H_A=H^{(n)}$, and $U_A(g)=U(g)^{\otimes n}$.
We define
\begin{align}
    &\HH_C:=\bigoplus_{\lambda\in\Lambda_n}\HH_{C,\lambda},
    \label{eq:TO-compressed-space}\\
    &\HH_{C,\lambda}\simeq\ran P_{n,\lambda},
    \label{eq:TO-compressed-blocks}\\
    &d_C:=\dim\HH_C=\sum_{\lambda\in\Lambda_n}\rank P_{n,\lambda}.
    \label{eq:TO-compressed-dimension}
\end{align}
We also write this system as $C_{n,\omega}$ when its dependence on $n$ and $\omega$ needs to be explicit.
For each $\lambda\in\Lambda_n$, choose a partial isometry $j_{n,\lambda}:\QQ_{n,\lambda}\to\HH_C$ with initial space $\ran P_{n,\lambda}$ and final space $\HH_{C,\lambda}$, so that
\begin{align}
    &j_{n,\lambda}^\dag j_{n,\lambda}=P_{n,\lambda},
    \label{eq:TO-identification-initial}\\
    &\ran j_{n,\lambda}=\HH_{C,\lambda},
    \label{eq:TO-identification-range}\\
    &\sum_{\lambda\in\Lambda_n}j_{n,\lambda}j_{n,\lambda}^\dag=I_C.
    \label{eq:TO-compressed-identifications}
\end{align}
Thus, the restriction of $j_{n,\lambda}$ to $\ran P_{n,\lambda}$ is an isometry onto the corresponding compressed block.

We define the lowest energy on each retained subspace by
\begin{align}
    &e_{n,\lambda}:=\min\spec\left(H_{n,\lambda}|_{\ran P_{n,\lambda}}\right).
    \label{eq:TO-min-energy}
\end{align}
This minimum exists because every retained $P_{n,\lambda}$ is nonzero.
We define the compressed Hamiltonian, representation, and state by
\begin{align}
    &H_C:=\sum_{\lambda\in\Lambda_n}j_{n,\lambda}(H_{n,\lambda}-e_{n,\lambda}I)j_{n,\lambda}^\dag,
    \label{eq:TO-compressed-H}\\
    &U_C(g):=\sum_{\lambda\in\Lambda_n}j_{n,\lambda}U_{n,\lambda}(g)j_{n,\lambda}^\dag,
    \label{eq:TO-compressed-G}\\
    &\eta_{n,\omega}:=\sum_{\lambda\in\Lambda_n}j_{n,\lambda}\widetilde\omega_{n,\lambda}j_{n,\lambda}^\dag.
    \label{eq:TO-compressed-state}
\end{align}
The compressed representation commutes with $H_C$ and inherits the $n$th power of the cocycle of $U$.
We define the $G$ orbit using these fixed operators:
\begin{align}
    &\eta_{n,\omega,g}:=U_C(g)\eta_{n,\omega}U_C(g)^\dag
    =\sum_{\lambda\in\Lambda_n}j_{n,\lambda}\widetilde\omega_{n,\lambda,g}j_{n,\lambda}^\dag.
    \label{eq:TO-compressed-state-orbit}
\end{align}
The labels, multiplicity states, and compressed Hamiltonian do not depend on $g$.
Moreover,
\begin{align}
    &\min\spec(H_C)=0,
    \label{eq:TO-compressed-minimum}\\
    &\max\spec(H_C)
    =\max_{\lambda\in\Lambda_n}
    \left\{\max\spec\left(H_{n,\lambda}|_{\ran P_{n,\lambda}}\right)-e_{n,\lambda}\right\}
    \leq 2h_0n^\alpha.
    \label{eq:TO-compressed-width}
\end{align}
The dimension estimates in Eqs.~\eqref{eq:TO-label-count} and~\eqref{eq:TO-Q-dim} give
\begin{align}
    &d_C=\sum_{\lambda\in\Lambda_n}\rank P_{n,\lambda}\leq(n+1)^{\frac{(d-1)(d+2)}{2}}.
    \label{eq:TO-iid-dim}
\end{align}
Thus, the compressed system has polynomial dimension and sublinear energy width, both of which are essential for implementing channels on the compressed system with a sublinear free-energy cost.

We choose a normalized vector $\ket{u_{n,\lambda}}\in\ran P_{n,\lambda}$ of energy $e_{n,\lambda}$ for each retained label. For a fixed $\lambda_0\in\Lambda_n$, we set $\ket{c_0}:=j_{n,\lambda_0}\ket{u_{n,\lambda_0}}$, which satisfies $H_C\ket{c_0}=0$. We define the residual states
\begin{align}
    &\xi_{n,\lambda}:=J_{n,\lambda}\left(\proj{u_{n,\lambda}}\otimes\pi_{\MM_{n,\lambda}}\right)J_{n,\lambda}^\dagger,
    \label{eq:TO-residual-state}
\end{align}
and the joint state after transfer by
\begin{align}
    &\Omega_{n,g}:=\sum_{\lambda\in\Lambda_n}\xi_{n,\lambda}\otimes j_{n,\lambda}\widetilde\omega_{n,\lambda,g}j_{n,\lambda}^\dagger.
    \label{eq:TO-transferred-state}
\end{align}
The following lemma transfers the group-orbit information to $C$ by an energy-preserving unitary, leaving the two systems correlated through the Schur label.

\begin{lemma}[Energy-preserving transfer to the compressed system]\label{lem:TO-transfer}
    Let $n$ satisfy $s_n>0$, and let $A,C,\widetilde\omega_{n,g},\ket{c_0}$, and $\Omega_{n,g}$ be defined above.
    Then there exists a unitary $V_n$ on $A\otimes C$ such that
    \begin{align}
        &[V_n,H_A+H_C]=0,
        \label{eq:TO-transfer-energy}\\
        &V_n\left(\widetilde\omega_{n,g}\otimes\proj{c_0}\right)V_n^\dag
        =\Omega_{n,g}
        \qquad\forall g\in G.
        \label{eq:TO-transferred}
    \end{align}
\end{lemma}
\begin{proof}
    We first change the zero-energy initial vector in $C$ according to the original block label. For each $\lambda\in\Lambda_n$, we choose a unitary $W_\lambda$ acting within the zero-energy eigenspace of $H_C$ and as the identity on its orthogonal complement such that $W_\lambda\ket{c_0}=j_{n,\lambda}\ket{u_{n,\lambda}}$. We define the unitary on $A\otimes C$ by
    \begin{align}
        &W:=\sum_{\lambda\in\Lambda_n}E_{n,\lambda}\otimes W_\lambda
        +\left(I_A-\sum_{\lambda\in\Lambda_n}E_{n,\lambda}\right)\otimes I_C,
        \label{eq:TO-controlled-ground-unitary}
    \end{align}
    where $E_{n,\lambda}:=J_{n,\lambda}(P_{n,\lambda}\otimes I_{\MM_{n,\lambda}})J_{n,\lambda}^\dagger$. These projections are mutually orthogonal and commute with $H_A$, so $W$ is unitary and commutes with $H_A+H_C$.

    We next swap the retained representation factor with its compressed copy. We define
    \begin{align}
        &S:=\left(\bigoplus_{\lambda\in\Lambda_n}S_\lambda\right)\oplus I_{\mathcal D^\perp},
        \label{eq:TO-direct-sum-swap}
    \end{align}
    where $\mathcal D:=\bigoplus_{\lambda\in\Lambda_n}\mathcal D_\lambda$, $\mathcal D_\lambda:=J_{n,\lambda}(\ran P_{n,\lambda}\otimes\MM_{n,\lambda})\otimes\HH_{C,\lambda}$, and $S_\lambda$ is the swap specified by
    \begin{align}
        &S_\lambda\left(J_{n,\lambda}(\ket u\otimes\ket v)\otimes j_{n,\lambda}\ket w\right)
        =J_{n,\lambda}(\ket w\otimes\ket v)\otimes j_{n,\lambda}\ket u
        \label{eq:TO-block-swap}
    \end{align}
    for $\ket u,\ket w\in\ran P_{n,\lambda}$ and $\ket v\in\MM_{n,\lambda}$. The swap preserves the total energy because the Hamiltonian of each compressed block differs, under the identification $j_{n,\lambda}$, from the corresponding original Hamiltonian only by the constant energy shift $e_{n,\lambda}$. The mutually orthogonal subspaces $\mathcal D_\lambda$ are invariant under $H_A+H_C$, so $S$ is an energy-preserving unitary.

    We define $V_n:=SW$. Its action on the initial subspace is
    \begin{align}
        &V_n(J_{n,\lambda}(\ket u\otimes\ket v)\otimes\ket{c_0})\notag\\
        &\quad=S(J_{n,\lambda}(\ket u\otimes\ket v)\otimes j_{n,\lambda}\ket{u_{n,\lambda}})\notag\\
        &\quad=J_{n,\lambda}(\ket{u_{n,\lambda}}\otimes\ket v)\otimes j_{n,\lambda}\ket u.
        \label{eq:TO-transfer}
    \end{align}
    By applying this identity to the matrix elements of each block of $\widetilde\omega_{n,g}$, we obtain Eq.~\eqref{eq:TO-transferred}.
\end{proof}

We now distill pure qubits from the residual states while retaining the compressed state. We use a register $B_l$ of $l$ qubits with zero Hamiltonian and trivial representation, and define $\kappa_l:=\proj{0}^{\otimes l}$. Its Gibbs state is $\gamma_{B_l}=I_{B_l}/2^l$, and $D(\kappa_l\Vert\gamma_{B_l})=l\ln(2)$. We write $\gamma_A=\gamma^{\otimes n}$, $Z_A=Z_H^n$, where $\gamma$ is the Gibbs state of the system with Hamiltonian $H$ and $Z_H=\tr(\ee^{-\beta H})$, and $c_{n,\lambda}:=D(\xi_{n,\lambda}\Vert\gamma_A)$. The next lemma shows how to obtain a common number of pure qubits for every retained block.

\begin{lemma}[Orbit-preserving compression and pure-qubit distillation]\label{lem:TO-separation}
    Let $n$ satisfy $s_n>0$, and let the original and compressed systems and their states be defined above.
    Let $c_{n,\min}:=\min_{\lambda\in\Lambda_n}c_{n,\lambda}$.
    Let $a,l_-$ be nonnegative integers satisfying
    \begin{align}
        &a\ln(2)\geq\ln(d_C),
        \label{eq:TO-blank-budget}\\
        &l_-\ln(2)\leq c_{n,\min}.
        \label{eq:TO-pure-budget}
    \end{align}
    Then there exists a time-translation-covariant CPTP map $\mathcal C_{n,\omega}:A\to C$ satisfying
    \begin{align}
        &\mathcal C_{n,\omega}(\widetilde\omega_{n,g})
        =\eta_{n,\omega,g}
        \qquad\forall g\in G.
        \label{eq:TO-exact-compression}
    \end{align}
    For every $\varepsilon>0$, there exists a finite-bath TO $\mathcal E_\varepsilon:AB_a\to CB_{l_-}$ such that
    \begin{align}
        &\sup_{g\in G}
        \td{\mathcal E_\varepsilon(\widetilde\omega_{n,g}\otimes\kappa_a)}
        {\eta_{n,\omega,g}\otimes\kappa_{l_-}}\leq\varepsilon.
        \label{eq:TO-separate}
    \end{align}
\end{lemma}
\begin{proof}
    We first define a CPTP map $\mathcal C_{n,\omega}:A\to C$ by
    \begin{align}
        &\mathcal C_{n,\omega}(X):=\tr_A\left(V_n(X\otimes\proj{c_0})V_n^\dagger\right),
        \label{eq:TO-compression-map}
    \end{align}
    where $V_n$ is the unitary in Lemma~\ref{lem:TO-transfer}. Since $V_n$ preserves total energy and $\proj{c_0}$ commutes with $H_C$, the map is time-translation covariant. Taking the partial trace in Eq.~\eqref{eq:TO-transferred} gives Eq.~\eqref{eq:TO-exact-compression}. We next show that the corresponding state conversion can be implemented by a thermal operation using pure qubits.

    We first prepare the initial state on $C$ from $a$ pure qubits. Since $H_C\ket{c_0}=0$ and $H_C\geq0$,
    \begin{align}
        &D(\proj{c_0}\Vert\gamma_C)=\ln(Z_C)\leq\ln(d_C)\leq a\ln(2),
        \label{eq:TO-blank}
    \end{align}
    where $Z_C:=\tr(\ee^{-\beta H_C})$ and $\gamma_C:=\ee^{-\beta H_C}/Z_C$. By Lemma~\ref{lem:TO-thermal}, there exists a TO $\mathcal P_\varepsilon:B_a\to C$ with $\mathrm T(\mathcal P_\varepsilon(\kappa_a),\proj{c_0})\leq\varepsilon/2$. With the ideal initial state, applying $V_n$ gives $\Omega_{n,g}$.

    We next distill the same number of pure qubits from every residual state. Since $\xi_{n,\lambda}$ is uniform on a $\dim\MM_{n,\lambda}$-dimensional subspace of the energy-$e_{n,\lambda}$ eigenspace,
    \begin{align}
        &c_{n,\lambda}=\beta e_{n,\lambda}+\ln(Z_A)-\ln(\dim\MM_{n,\lambda}).
        \label{eq:TO-residual-cost}
    \end{align}
    For each retained label, $l_-\ln(2)\leq c_{n,\lambda}$, so Lemma~\ref{lem:TO-thermal} supplies a TO $\mathcal D_\lambda:A\to B_{l_-}$ satisfying
    \begin{align}
        &\mathrm T(\mathcal D_\lambda(\xi_{n,\lambda}),\kappa_{l_-})\leq\varepsilon/2.
        \label{eq:TO-branch-distillation}
    \end{align}
    By Lemma~\ref{lem:TO-controlled}, using the projections $j_{n,\lambda}j_{n,\lambda}^\dagger$ that commute with $H_C$, we obtain a controlled TO $\mathcal D_{\mathrm{ctrl}}:AC\to CB_{l_-}$ satisfying
    \begin{align}
        &\mathcal D_{\mathrm{ctrl}}(\Omega_{n,g})=\sum_{\lambda\in\Lambda_n}j_{n,\lambda}\widetilde\omega_{n,\lambda,g}j_{n,\lambda}^\dagger\otimes\mathcal D_\lambda(\xi_{n,\lambda}).
        \label{eq:TO-controlled-distillation-output}
    \end{align}
    The triangle inequality gives
    {\color{black}
\begin{align}
    &\mathrm T(\mathcal D_{\mathrm{ctrl}}(\Omega_{n,g}),\eta_{n,\omega,g}\otimes\kappa_{l_-}) \leq\sum_{\lambda\in\Lambda_n}\tr(\widetilde\omega_{n,\lambda})\mathrm T(\mathcal D_\lambda(\xi_{n,\lambda}),\kappa_{l_-})\leq\varepsilon/2.
    \label{eq:TO-product-bound}
\end{align}
}

    Finally, we define $\mathcal E_\varepsilon$ as the composition of $\mathcal P_\varepsilon$ on the auxiliary qubits, $V_n$, and $\mathcal D_{\mathrm{ctrl}}$. Each step is a TO. By contractivity and the triangle inequality,
    {\color{black}
    \begin{align}
        &\mathrm T(\mathcal E_\varepsilon(\widetilde\omega_{n,g}\otimes\kappa_a),\eta_{n,\omega,g}\otimes\kappa_{l_-}) \leq\mathrm T(\mathcal P_\varepsilon(\kappa_a),\proj{c_0})+\mathrm T(\mathcal D_{\mathrm{ctrl}}(\Omega_{n,g}),\eta_{n,\omega,g}\otimes\kappa_{l_-})\leq\varepsilon.
    \end{align}
}
    The bound holds uniformly over $g\in G$.
\end{proof}

We next show that the approximate states can be reconstructed from the compressed states by preparing the residual states using pure qubits and applying the inverse of the transfer unitary.

\begin{lemma}[Orbit-preserving thermal reconstruction]\label{lem:TO-reconstruction}
    Let $n$ satisfy $s_n>0$, and let the original and compressed systems and their states be defined above.
    Let $c_{n,\max}:=\max_{\lambda\in\Lambda_n}c_{n,\lambda}$.
    Let $l_+$ be a nonnegative integer satisfying
    \begin{align}
        &l_+\ln(2)\geq c_{n,\max}.
        \label{eq:TO-formation-budget}
    \end{align}
    Then there exists a time-translation-covariant CPTP map $\mathcal R_{n,\omega}:C\to A$ satisfying
    \begin{align}
        &\mathcal R_{n,\omega}(\eta_{n,\omega,g})
        =\widetilde\omega_{n,g}
        \qquad\forall g\in G.
        \label{eq:TO-exact-recovery}
    \end{align}
    For every $\varepsilon>0$, there exists a finite-bath TO $\mathcal F_\varepsilon:CB_{l_+}\to A$ such that
    \begin{align}
        &\sup_{g\in G}
        \td{\mathcal F_\varepsilon(\eta_{n,\omega,g}\otimes\kappa_{l_+})}
        {\widetilde\omega_{n,g}}\leq\varepsilon.
        \label{eq:TO-reconstruct}
    \end{align}
\end{lemma}
\begin{proof}
    We first define a CPTP map $\mathcal R_{n,\omega}:C\to A$ by
    \begin{align}
        &\mathcal R_{n,\omega}(Y):=\sum_{\lambda\in\Lambda_n}J_{n,\lambda}\left((j_{n,\lambda}^\dagger Yj_{n,\lambda})\otimes\pi_{\MM_{n,\lambda}}\right)J_{n,\lambda}^\dagger.
        \label{eq:TO-recovery-map}
    \end{align}
    The map is completely positive and trace preserving by Eq.~\eqref{eq:TO-compressed-identifications}. The definitions of $H_A$ and $H_C$ give
    \begin{align}
        &H_AJ_{n,\lambda}=J_{n,\lambda}(H_{n,\lambda}\otimes I_{\MM_{n,\lambda}}),
        \label{eq:TO-recovery-energy-inclusion}\\
        &H_Cj_{n,\lambda}=j_{n,\lambda}(H_{n,\lambda}-e_{n,\lambda}I).
        \label{eq:TO-recovery-energy-identification}
    \end{align}
    Since the scalar phases from $e_{n,\lambda}$ cancel within each block, we obtain
    \begin{align}
        &\mathcal R_{n,\omega}(\ee^{-itH_C}Y\ee^{itH_C})\notag\\
        &\quad=\sum_\lambda J_{n,\lambda}\bigl(\ee^{-itH_{n,\lambda}}j_{n,\lambda}^\dagger Yj_{n,\lambda}\ee^{itH_{n,\lambda}}\otimes\pi_{\MM_{n,\lambda}}\bigr)J_{n,\lambda}^\dagger\notag\\
        &\quad=\ee^{-itH_A}\mathcal R_{n,\omega}(Y)\ee^{itH_A}.
        \label{eq:TO-recovery-time-covariance}
    \end{align}
    Substituting Eq.~\eqref{eq:TO-compressed-state-orbit} proves Eq.~\eqref{eq:TO-exact-recovery}. We next show that the corresponding state conversion can be implemented by a thermal operation using pure qubits.

    Since $D(\xi_{n,\lambda}\Vert\gamma_A)=c_{n,\lambda}\leq l_+\ln(2)$, Lemma~\ref{lem:TO-thermal} gives a TO $\mathcal F_\lambda:B_{l_+}\to A$ for each retained label with
    \begin{align}
        &\mathrm T(\mathcal F_\lambda(\kappa_{l_+}),\xi_{n,\lambda})\leq\varepsilon.
        \label{eq:TO-branch-formation}
    \end{align}

    We apply Lemma~\ref{lem:TO-controlled} with the projections $j_{n,\lambda}j_{n,\lambda}^\dagger$ to obtain a TO $\mathcal F_{\mathrm{ctrl}}:CB_{l_+}\to AC$ satisfying
    \begin{align}
        &\mathcal F_{\mathrm{ctrl}}(\eta_{n,\omega,g}\otimes\kappa_{l_+})
        =\sum_{\lambda\in\Lambda_n}\mathcal F_\lambda(\kappa_{l_+})\otimes j_{n,\lambda}\widetilde\omega_{n,\lambda,g}j_{n,\lambda}^\dagger.
        \label{eq:TO-controlled-formation-output}
    \end{align}
    Hence
    {\color{black}
\begin{align}
    &\mathrm T(\mathcal F_{\mathrm{ctrl}}(\eta_{n,\omega,g}\otimes\kappa_{l_+}),\Omega_{n,g}) \leq\sum_{\lambda\in\Lambda_n}\tr(\widetilde\omega_{n,\lambda})\mathrm T(\mathcal F_\lambda(\kappa_{l_+}),\xi_{n,\lambda})\leq\varepsilon.
    \label{eq:TO-reconstruction-product-bound}
\end{align}
}

    Finally, using the energy-preserving unitary $V_n$ constructed in Lemma~\ref{lem:TO-transfer}, we define the thermal operation $\mathcal F_\varepsilon:CB_{l_+}\to A$ by
    \begin{align}
        &\mathcal F_\varepsilon(Y):=\tr_C\left(V_n^\dagger\mathcal F_{\mathrm{ctrl}}(Y)V_n\right).
        \label{eq:TO-reconstruction-channel}
    \end{align}
    Equation~\eqref{eq:TO-transferred} and contractivity give
    \begin{align}
        &\mathrm T(\mathcal F_\varepsilon(\eta_{n,\omega,g}\otimes\kappa_{l_+}),\widetilde\omega_{n,g})
        \leq\mathrm T(\mathcal F_{\mathrm{ctrl}}(\eta_{n,\omega,g}\otimes\kappa_{l_+}),\Omega_{n,g})\leq\varepsilon
        \label{eq:TO-reconstruction-error}
    \end{align}
    for every $g\in G$.
\end{proof}

\subsection{Implementation of channels on compressed systems}\label{sec:TO-simulation}

We next bound the pure-qubit cost of implementing a time-translation-covariant channel between the compressed systems. The following lemma is based on the covariant Stinespring dilation and pure-energy-state formation developed in Lemma~7.2 and Proposition~3.2 of Ref.~\cite{faist2021thermodynamic}. A similar construction was recently used in Proposition~4 of the Supplemental Material of Ref.~\cite{alexander2026gibbs} to bound the work cost of implementing time-translation-covariant channels under thermal operations. Here, we derive an upper bound in terms of the input and output dimensions and the output energy width, allowing the input and output systems to differ.

For systems $C,C'$ with dimensions $d,d'$ and output energy width $W':=\diam\spec(H_{C'})$, we set
\begin{align}
    &b:=\left\lceil\frac{\ln\bigl(d'(dd'+1)\bigr)+\beta W'}{\ln(2)}\right\rceil.
    \label{eq:TO-simulation-cost}
\end{align}
The following lemma shows that this number of pure qubits suffices for arbitrary implementation accuracy.
\begin{lemma}[Thermal implementation of a time-translation-covariant channel]\label{lem:TO-simulation}
    Let $C,C'$ be finite-dimensional systems with Hamiltonians $H_C,H_{C'}$, and let $\Gamma:C\to C'$ be a time-translation-covariant CPTP map. At inverse temperature $\beta>0$, let $b$ be defined by Eq.~\eqref{eq:TO-simulation-cost}. For every $\varepsilon>0$, there exists a finite-bath TO $\mathcal G_\varepsilon:CB_b\to C'$ satisfying
    \begin{align}
        &\norm{\mathcal G_\varepsilon(\cdot\otimes\kappa_b)-\Gamma}_\diamond\leq\varepsilon.
        \label{eq:TO-simulation-uniform}
    \end{align}
\end{lemma}
\begin{proof}
    We first construct an energy-preserving unitary realization of $\Gamma$ using a pure auxiliary state. We then bound the number of pure qubits required to prepare this auxiliary state by thermal operations.
    We shift the energy origins so that the ground energies of both systems are zero. Time-translation covariance implies that the Choi operator of $\Gamma$ commutes with $H_{C'}\otimes I_C-I_{C'}\otimes H_C^{\mathsf T}$. Diagonalizing the Choi operator within its eigenspaces gives at most $dd'$ Kraus operators $K_j$ satisfying
    \begin{align}
        &\Gamma(X)=\sum_j K_jXK_j^\dagger,
        \label{eq:TO-kraus-channel}\\
        &H_{C'}K_j-K_jH_C=\nu_jK_j,
        \label{eq:TO-kraus-energy}
    \end{align}
    with $\sum_jK_j^\dagger K_j=I_C$. We choose an environment $E$ with an orthonormal basis consisting of one vector $\ket j$ per Kraus operator and an additional vector $\ket{e_0}$. We define $H_E:=-\sum_j\nu_j\proj j$ and an isometry $V:C\to C'E$ by
    \begin{align}
        &V:=\sum_j K_j\otimes\ket j.
        \label{eq:TO-stinespring}
    \end{align}
    Indeed, $V^\dagger V=I_C$, and
    {\color{black}
\begin{align}
    &(H_{C'}+H_E)V=\sum_j(H_{C'}K_j-\nu_jK_j)\otimes\ket j =VH_C.
    \label{eq:TO-dilation-energy}
\end{align}
}

    We choose ground-state vectors $\ket{a_0}$ and $\ket{b_0}$ of $C$ and $C'$, respectively, and consider the map
    \begin{align}
        &\ket\varphi_C\ket{b_0}_{C'}\ket{e_0}_E\longmapsto\ket{a_0}_C(V\ket\varphi)_{C'E}.
        \label{eq:TO-channel-unitary}
    \end{align}
    By construction, this map is an isometry and preserves the total energy. In each eigenspace of the total Hamiltonian, the input subspace and its image under the isometry have the same dimension. Their orthogonal complements within the eigenspace therefore also have the same dimension. By extending the isometry to a unitary in each eigenspace and taking their direct sum, we obtain a unitary $U$ satisfying $[U,H_C+H_{C'}+H_E]=0$. The channel is realized as
    \begin{align}
        &\Gamma(X)=\tr_{CE}\bigl(U(X\otimes\chi)U^\dagger\bigr),
        \label{eq:TO-exact-channel-dilation}
    \end{align}
    where $\chi:=\proj{b_0}_{C'}\otimes\proj{e_0}_E$.

    We next bound the free energy of $\chi$. Since $H_C\geq0$ and $0\leq H_{C'}\leq W'I_{C'}$, the energy shifts satisfy $\nu_j\leq W'$. Thus $Z_E=1+\sum_j\ee^{\beta\nu_j}\leq(dd'+1)\ee^{\beta W'}$ and $Z_{C'}\leq d'$. The state $\chi$ is a pure zero-energy eigenstate, so
    {\color{black}
\begin{align}
    &D(\chi\Vert\gamma_{C'}\otimes\gamma_E)=\ln(Z_{C'}Z_E) \leq\ln\bigl(d'(dd'+1)\bigr)+\beta W'\leq b\ln(2).
    \label{eq:TO-channel-ancilla-cost}
\end{align}
}

    By Lemma~\ref{lem:TO-thermal}, there exists a TO $\mathcal P_\varepsilon:B_b\to C'E$ such that $\norm{\widetilde\chi-\chi}_1\leq\varepsilon$, where $\widetilde\chi:=\mathcal P_\varepsilon(\kappa_b)$. We define the TO $\mathcal G_\varepsilon:CB_b\to C'$ by
    \begin{align}
        &\mathcal G_\varepsilon(Y):=\tr_{CE}\bigl(U(\id_C\otimes\mathcal P_\varepsilon)(Y)U^\dagger\bigr).
        \label{eq:TO-simulation-map}
    \end{align}
    For any reference system $R$ and state $\zeta_{RC}$, contractivity gives
    {\color{black}
\begin{align}
    &\norm{(\id_R\otimes\mathcal G_\varepsilon)(\zeta_{RC}\otimes\kappa_b)-(\id_R\otimes\Gamma)(\zeta_{RC})}_1 \leq\norm{\zeta_{RC}\otimes(\widetilde\chi-\chi)}_1=\norm{\widetilde\chi-\chi}_1\leq\varepsilon.
    \label{eq:TO-simulation-proof-bound}
\end{align}
}
    By Theorem~3.51 of Ref.~\cite{watrous2018theory}, taking the supremum over the reference-assisted inputs gives the diamond-norm bound in Eq.~\eqref{eq:TO-simulation-uniform}.
\end{proof}

\subsection{Proof of the optimal conversion rate}\label{sec:TO-main}
We now combine thermal compression, channel implementation, and reconstruction to prove the optimal conversion rate under $G$-covariant thermal operations. For convenience, we restate the theorem below.

\begin{theoremrestatement}{thm:TO-rate}
    Let $\rho$ and $\sigma$ be states on finite-dimensional Hilbert spaces $\HH$ and $\HH'$ with Hamiltonians $H$ and $H'$, respectively. Let $G$ be a compact Lie group with continuous projective unitary representations $U(g)$ on $\HH$ and $U'(g)$ on $\HH'$, satisfying $[U(g),H]=0$ and $[U'(g),H']=0$ for every $g\in G$. At any fixed inverse temperature $\beta>0$, we have
    \begin{align*}
        &R_{\TO_G}(\rho\to\sigma)=\min\{R_{\GP}(\rho\to\sigma),R_{\TC_G}(\rho\to\sigma)\}.
        \tag{\ref{eq:TO-rate}}
    \end{align*}
\end{theoremrestatement}
\begin{proof}
    The inclusions $\TO_G\subset\GP$ and $\TO_G\subset\TC_G$ give the upper bound. A Gibbs target can be prepared freely and is $G$-invariant, so the rate is infinite. If the right-hand side of Eq.~\eqref{eq:TO-rate} is zero, the upper bound suffices. It remains to prove achievability for $D_\rho,D_\sigma>0$ and a positive minimum. We choose finite rates
    \begin{align}
        &0<r<s<\min\{R_{\GP}(\rho\to\sigma),R_{\TC_G}(\rho\to\sigma)\}.
        \label{eq:TO-rate-margin}
    \end{align}

    We first determine the leading numbers of pure qubits in the compression and reconstruction. For a state $\omega$ on a system with Hamiltonian $H$ and Gibbs state $\gamma$, we write $D_\omega:=D(\omega\Vert\gamma)$ and use the constructions in Subsecs.~\ref{sec:TO-typical} and~\ref{sec:TO-separation}, with state dependence made explicit by $C_{n,\omega}$, $d_{n,\omega}:=\dim C_{n,\omega}$, and $W_{n,\omega}:=\diam\spec(H_{C_{n,\omega}})$. Equation~\eqref{eq:TO-residual-cost} gives
    \begin{align}
        &c_{n,\lambda}=\beta e_{n,\lambda}+n\ln(Z_H)-\ln(\dim\MM_{n,\lambda}).
        \label{eq:TO-iid-cost}
    \end{align}
    The energy window in Eq.~\eqref{eq:TO-typical-energy-window} and the multiplicity estimate in Eq.~\eqref{eq:TO-mult} imply
    {\color{black}
\begin{align}
    &\max_{\lambda\in\Lambda_n}\left|\frac{c_{n,\lambda}}{n}-D_\omega\right| \leq\beta h_0n^{\alpha-1}+\max_{\lambda\in\Lambda_n}\left|\frac{\ln(\dim\MM_{n,\lambda})}{n}-S(\omega)\right|\to0.
    \label{eq:TO-iid-cost-limit}
\end{align}
}
    We choose the integers in Lemmas~\ref{lem:TO-separation} and~\ref{lem:TO-reconstruction} as
    \begin{align}
        &a_{n,\omega}:=\left\lceil\frac{\ln(d_{n,\omega})}{\ln(2)}\right\rceil,
        \label{eq:TO-initial-qubit-choice}\\
        &l^-_{n,\omega}:=\left\lfloor\frac{\min_{\lambda\in\Lambda_n}c_{n,\lambda}}{\ln(2)}\right\rfloor,
        \label{eq:TO-distilled-qubit-choice}\\
        &l^+_{n,\omega}:=\left\lceil\frac{\max_{\lambda\in\Lambda_n}c_{n,\lambda}}{\ln(2)}\right\rceil.
        \label{eq:TO-integer-choices}
    \end{align}
    The polynomial dimension bound in Eq.~\eqref{eq:TO-iid-dim} gives $a_{n,\omega}=O(\ln(n))$. Since the integer rounding changes the free-energy quantities by less than $\ln(2)$, Eq.~\eqref{eq:TO-iid-cost-limit} gives
    \begin{align}
        &\lim_{n\to\infty}\frac{l^-_{n,\omega}\ln(2)}{n}=D_\omega,
        \label{eq:TO-iid-distillation-limit}\\
        &\lim_{n\to\infty}\frac{l^+_{n,\omega}\ln(2)}{n}=D_\omega.
        \label{eq:TO-iid-formation-limit}
    \end{align}
    These choices are independent of the implementation accuracy.

    We next prepare the initial pure qubits from a small subset of the input copies. We write $N$ for the total input copy number. By Lemma~\ref{lem:TO-bootstrap}, there are TOs $\mathcal S_k$ and a constant $c_\rho>0$ that prepare $\lfloor c_\rho k\rfloor$ pure qubits from $2k$ copies of every $\rho_g$ with vanishing uniform error. We set $k_N:=\lceil K\ln(N+1)\rceil$ with a fixed constant $K>0$ large enough that $\lfloor c_\rho k_N\rfloor\geq a_{n,\rho}$ for all sufficiently large $N$, where $n:=N-2k_N$. Such a choice exists since $a_{n,\rho}=O(\ln(n))$. We set $m:=\lfloor sn\rfloor$. We apply $\mathcal S_{k_N}$ to the first $2k_N$ copies and discard the surplus qubits, leaving $n$ copies for the main conversion. Since $k_N\to\infty$ and $k_N/N\to0$, the preparation error tends to zero and $n/N\to1$. The output of $\mathcal S_{k_N}$ is independent of $g$ by its construction in Lemma~\ref{lem:TO-bootstrap}.

    We transfer the desired conversion to the compressed systems. Since $s<R_{\TC_G}(\rho\to\sigma)$, there exist channels $\mathcal L_n\in\TC_G$ satisfying
    \begin{align}
        &\sup_{g\in G}\mathrm T(\mathcal L_n(\rho_g^{\otimes n}),\sigma_g^{\otimes m})
        =\mathrm T(\mathcal L_n(\rho^{\otimes n}),\sigma^{\otimes m})\to0.
        \label{eq:TO-original-orbit-error}
    \end{align}
    We define a CPTP map $\Gamma_n:C_{n,\rho}\to C_{m,\sigma}$ by
    \begin{align}
        &\Gamma_n:=\mathcal C_{m,\sigma}\circ\mathcal L_n\circ\mathcal R_{n,\rho}.
        \label{eq:TO-compressed-channel}
    \end{align}
    Every constituent map is time-translation covariant by Lemmas~\ref{lem:TO-separation} and~\ref{lem:TO-reconstruction} and the choice of $\mathcal L_n$. The exact compression and reconstruction identities, contractivity, and the triangle inequality give
    {\color{black}
\begin{align}
    &\sup_{g\in G}\mathrm T(\Gamma_n(\eta_{n,\rho,g}),\eta_{m,\sigma,g}) \leq\mathrm T(\widetilde\rho_n,\rho^{\otimes n})+\mathrm T(\mathcal L_n(\rho^{\otimes n}),\sigma^{\otimes m})+\mathrm T(\widetilde\sigma_m,\sigma^{\otimes m})\to0.
    \label{eq:TO-compressed-channel-error}
\end{align}
}

    We next bound the cost of implementing $\Gamma_n$ and reconstructing the target. Lemma~\ref{lem:TO-simulation} provides a TO implementing $\Gamma_n$ with diamond-norm error at most $2/N$ using
    \begin{align}
        &b_n:=\left\lceil\frac{\ln\bigl(d_{m,\sigma}(d_{n,\rho}d_{m,\sigma}+1)\bigr)+\beta W_{m,\sigma}}{\ln(2)}\right\rceil
        \label{eq:TO-central-cost}
    \end{align}
    pure qubits. By the polynomial dimension bound in Eq.~\eqref{eq:TO-iid-dim} and the sublinear energy width in Eq.~\eqref{eq:TO-compressed-width}, $b_n/n\to0$. Since $m/n\to s$, Eqs.~\eqref{eq:TO-iid-distillation-limit} and~\eqref{eq:TO-iid-formation-limit} give
    \begin{align}
        &\lim_{n\to\infty}\frac{(l^-_{n,\rho}-b_n-l^+_{m,\sigma})\ln(2)}{n}=D_\rho-sD_\sigma>0.
        \label{eq:TO-resource-balance}
    \end{align}
    Hence $l^-_{n,\rho}\geq b_n+l^+_{m,\sigma}$ for all sufficiently large $n$.

    We now construct the full thermal protocol $\Phi_N$. After the initial preparation, we use the separation and reconstruction TOs in Lemmas~\ref{lem:TO-separation} and~\ref{lem:TO-reconstruction} with trace-distance accuracy $1/N$, and the central TO from Lemma~\ref{lem:TO-simulation}. The ideal sequence of transformations is
    \begin{align}
        \widetilde\rho_{n,g}\otimes\kappa_{a_{n,\rho}}
        &\xrightarrow{\mathcal E_{1/N}}\eta_{n,\rho,g}\otimes\kappa_{l^-_{n,\rho}}\notag\\
        &\xrightarrow{\mathcal G_{2/N}}\eta_{m,\sigma,g}\otimes\kappa_{l^-_{n,\rho}-b_n}\notag\\
        &\xrightarrow{\text{discard}}\eta_{m,\sigma,g}\otimes\kappa_{l^+_{m,\sigma}}\notag\\
        &\xrightarrow{\mathcal F_{1/N}}\widetilde\sigma_{m,g}.
        \label{eq:TO-physical-protocol}
    \end{align}
    The central arrow includes the conversion error in Eq.~\eqref{eq:TO-compressed-channel-error}; the arrows act as the identity on unused resource registers. By contractivity, the triangle inequality, and the approximation bounds of the lemmas,
    {\color{black}
\begin{align}
        &\sup_{g\in G}\mathrm T(\Phi_N(\rho_g^{\otimes N}),\sigma_g^{\otimes m})\notag\\
        &\quad\leq\mathrm T(\mathcal S_{k_N}(\rho^{\otimes 2k_N}),\kappa_{\lfloor c_\rho k_N\rfloor})+2\mathrm T(\widetilde\rho_n,\rho^{\otimes n})+2\mathrm T(\widetilde\sigma_m,\sigma^{\otimes m})+\mathrm T(\mathcal L_n(\rho^{\otimes n}),\sigma^{\otimes m})+\frac{3}{N}\to0.
        \label{eq:TO-total-error}
    \end{align}
}

    Finally, by Lemma~\ref{lem:TO-twirling}, the group average
    \begin{align}
        &\overline\Phi_N:=\int_G\mathcal U'_{g^{-1},m}\circ\Phi_N\circ\mathcal U_{g,N}\,dg
        \label{eq:TO-final-twirl}
    \end{align}
    belongs to $\TO_G$. By convexity and unitary invariance of trace distance,
    \begin{align}
        &\mathrm T(\overline\Phi_N(\rho^{\otimes N}),\sigma^{\otimes m})\leq\sup_{g\in G}\mathrm T(\Phi_N(\rho_g^{\otimes N}),\sigma_g^{\otimes m})\to0.
        \label{eq:TO-twirled-error}
    \end{align}
    Since $n/N\to1$ and $s>r$, we have $m\geq\lfloor rN\rfloor$ for all sufficiently large $N$. We discard surplus target copies and use Gibbs replacement for the finitely many remaining $N$. This proves achievability of every finite positive rate strictly below the right-hand side of Eq.~\eqref{eq:TO-rate}.
\end{proof}

\subsection{Gibbs-preserving operations}\label{sec:GP-main}
We now prove Theorem~\ref{thm:GP-rate}. As in the proof of Theorem~\ref{thm:TO-rate}, we separate the free energy from the information retained in the compressed systems. The only modification required is the implementation of the channel between the compressed systems. While Lemma~\ref{lem:TO-simulation} implements time-translation-covariant channels by TO, here we implement arbitrary channels by GP.

To implement an arbitrary channel $\Gamma:C\to C'$ by GP, we use pure qubits to ensure that the contribution of $\Gamma$ to the output Gibbs state is sufficiently small. The remaining contribution can then be chosen to make the overall channel Gibbs preserving. This construction is based on Proposition~3.1 of Ref.~\cite{faist2021thermodynamic}, which characterizes the implementation cost with an information battery by an inequality between positive reference operators. Writing $d':=\dim C'$ and $W':=\diam\spec(H_{C'})$, we shift the ground energy of $C'$ to zero and obtain
\begin{align}
    &-\ln(\lambda_{\min}(\gamma_{C'}))=\beta W'+\ln(Z_{C'})\leq\beta W'+\ln(d').
    \label{eq:GP-cost-width}
\end{align}
We therefore choose
\begin{align}
    &b:=\max\left\{1,\left\lceil\frac{\ln(d')+\beta W'}{\ln(2)}\right\rceil\right\}.
    \label{eq:GP-simulation-cost}
\end{align}
The following lemma gives an exact implementation without assuming time-translation covariance.
\begin{lemma}[Gibbs-preserving implementation of an arbitrary channel]\label{lem:GP-simulation}
    Let $C,C'$ be finite-dimensional systems with Gibbs states $\gamma_C,\gamma_{C'}$ at inverse temperature $\beta>0$, and let $\Gamma:C\to C'$ be a CPTP map. Let $b$ be defined by Eq.~\eqref{eq:GP-simulation-cost}. Then there exists a Gibbs-preserving CPTP map $\mathcal G:CB_b\to C'$ satisfying
    \begin{align}
        &\mathcal G(X\otimes\kappa_b)=\Gamma(X)\qquad\forall X\in\ops(\HH_C).
        \label{eq:GP-simulation-exact}
    \end{align}
\end{lemma}
\begin{proof}
    We construct a channel that applies $\Gamma$ when the auxiliary qubits are in the state $\kappa_b$, and otherwise prepares a fixed state chosen to ensure Gibbs preservation. Since $\Gamma(\gamma_C)$ is a state, the choice of $b$ implies
    \begin{align}
        &2^{-b}\Gamma(\gamma_C)\leq2^{-b}I_{C'}\leq\gamma_{C'}.
        \label{eq:GP-subpreserving}
    \end{align}
    This is the reference-operator inequality in Proposition~3.1 of Ref.~\cite{faist2021thermodynamic} with reference operators $\gamma_C,\gamma_{C'}$ and resource cost $b\ln(2)$.

    We define the map $\mathcal G:CB_b\to C'$ by
    {\color{black}
\begin{align}
    &\mathcal G(Z):=\Gamma\bigl((I_C\otimes\bra{0_b})Z(I_C\otimes\ket{0_b})\bigr) +\tr\bigl([I_C\otimes(I_{B_b}-\kappa_b)]Z\bigr)\tau,
    \label{eq:GP-completion-map}
\end{align}
}
    where $\ket{0_b}:=\ket0^{\otimes b}$ and
    \begin{align}
        &\tau:=\frac{\gamma_{C'}-2^{-b}\Gamma(\gamma_C)}{1-2^{-b}}.
        \label{eq:GP-completion-state}
    \end{align}
    Equation~\eqref{eq:GP-subpreserving} and $b\geq1$ ensure that $\tau$ is a normalized positive state. Both terms in Eq.~\eqref{eq:GP-completion-map} are completely positive and their traces sum to $\tr(Z)$, so $\mathcal G$ is CPTP.

    Substitution of $X\otimes\kappa_b$ gives Eq.~\eqref{eq:GP-simulation-exact}. Substitution of the Gibbs state gives
    {\color{black}
\begin{align}
    &\mathcal G(\gamma_C\otimes\gamma_{B_b})=2^{-b}\Gamma(\gamma_C)+(1-2^{-b})\tau =\gamma_{C'},
    \label{eq:GP-simulation-preserving}
\end{align}
}
    which proves Gibbs preservation.
\end{proof}

We now use this exact implementation to prove Theorem~\ref{thm:GP-rate}, which we restate below.

\begin{theoremrestatement}{thm:GP-rate}
    Let $\rho$ and $\sigma$ be states on finite-dimensional Hilbert spaces $\HH$ and $\HH'$ with Hamiltonians $H$ and $H'$, respectively. Let $G$ be a compact Lie group with continuous projective unitary representations $U(g)$ on $\HH$ and $U'(g)$ on $\HH'$, satisfying $[U(g),H]=0$ and $[U'(g),H']=0$ for every $g\in G$. At any fixed inverse temperature $\beta>0$, we have
    \begin{align*}
        &R_{\GP_G}(\rho\to\sigma)=\min\{R_{\GP}(\rho\to\sigma),R_{\Cov_G}(\rho\to\sigma)\}.
        \tag{\ref{eq:GP-main-rate}}
    \end{align*}
\end{theoremrestatement}
\begin{proof}
    The inclusion $\GP_G\subset\GP\cap\Cov_G$ gives the upper bound. A Gibbs target is freely preparable and $G$-invariant, so the rate is infinite. If the right-hand side of Eq.~\eqref{eq:GP-main-rate} is zero, the upper bound suffices. As in the proof of Theorem~\ref{thm:TO-rate}, we need only prove achievability for $D_\rho,D_\sigma>0$ and a positive minimum. We choose finite rates
    \begin{align}
        &0<r<s<\min\{R_{\GP}(\rho\to\sigma),R_{\Cov_G}(\rho\to\sigma)\}.
        \label{eq:GP-rate-margin}
    \end{align}
    We use the same compressed systems, numbers of pure qubits, and initial preparation as in the proof of Theorem~\ref{thm:TO-rate}, with $k_N=\lceil K\ln(N+1)\rceil$, $n=N-2k_N$, and $m=\lfloor sn\rfloor$.

    Since $s<R_{\Cov_G}(\rho\to\sigma)$, we choose channels $\mathcal L_n\in\Cov_G$ with $\sup_{g\in G}\mathrm T(\mathcal L_n(\rho_g^{\otimes n}),\sigma_g^{\otimes m})\to0$. We define a CPTP map $\Gamma_n:C_{n,\rho}\to C_{m,\sigma}$ by
    \begin{align}
        &\Gamma_n:=\mathcal C_{m,\sigma}\circ\mathcal L_n\circ\mathcal R_{n,\rho}.
        \label{eq:GP-compressed-channel}
    \end{align}
    The estimate in Eq.~\eqref{eq:TO-compressed-channel-error} holds by the same argument, without requiring $\Gamma_n$ to be time-translation covariant.

    Lemma~\ref{lem:GP-simulation} implements $\Gamma_n$ exactly using
    \begin{align}
        &b_n:=\max\left\{1,\left\lceil\frac{\ln(d_{m,\sigma})+\beta W_{m,\sigma}}{\ln(2)}\right\rceil\right\}
        \label{eq:GP-central-bound}
    \end{align}
    pure qubits. By Eqs.~\eqref{eq:TO-iid-dim} and~\eqref{eq:TO-compressed-width}, $b_n/n\to0$. Consequently,
    \begin{align}
        &\lim_{n\to\infty}\frac{(l^-_{n,\rho}-b_n-l^+_{m,\sigma})\ln(2)}{n}=D_\rho-sD_\sigma>0,
        \label{eq:GP-resource-balance}
    \end{align}
    so the extracted pure qubits suffice for both channel implementation and reconstruction.

    We use the protocol in Eq.~\eqref{eq:TO-physical-protocol}, replacing the central TO by the GP in Lemma~\ref{lem:GP-simulation}. The resulting overall channel $\Phi_N$ is Gibbs preserving because each step is Gibbs preserving. The compression and reconstruction accuracies are $1/N$, and the central implementation is exact. The same error estimate as in Eq.~\eqref{eq:TO-total-error} now gives
    {\color{black}
\begin{align}
        &\sup_{g\in G}\mathrm T(\Phi_N(\rho_g^{\otimes N}),\sigma_g^{\otimes m})\notag\\
        &\quad\leq\mathrm T(\mathcal S_{k_N}(\rho^{\otimes2k_N}),\kappa_{\lfloor c_\rho k_N\rfloor})+2\mathrm T(\widetilde\rho_n,\rho^{\otimes n})+2\mathrm T(\widetilde\sigma_m,\sigma^{\otimes m})+\mathrm T(\mathcal L_n(\rho^{\otimes n}),\sigma^{\otimes m})+\frac{2}{N}\to0.
        \label{eq:GP-total-error}
    \end{align}
}

    Finally, Lemma~\ref{lem:TO-twirling} ensures that the group average in Eq.~\eqref{eq:TO-final-twirl} belongs to $\GP_G$, since the Gibbs states are $G$-invariant. The error does not increase, by the same argument as in Eq.~\eqref{eq:TO-twirled-error}. Since $n/N\to1$ and $s>r$, we discard surplus copies for all sufficiently large $N$ and use Gibbs replacement for the finitely many remaining $N$. This establishes achievability of every finite positive rate strictly below the right-hand side of Eq.~\eqref{eq:GP-main-rate}.
\end{proof}

\subsection{Explicit expressions for the conversion rates}\label{sec:thermo-qgt}
We now express the conversion rates in Theorems~\ref{thm:TO-rate} and~\ref{thm:GP-rate} in terms of metric adjusted quantum geometric tensors and symmetry subgroups. To this end, we first introduce a compact Lie group that incorporates both time translations and the additional symmetry $G$. We then apply the characterization of asymptotic conversion rates under covariant operations established in Ref.~\cite{yamaguchi2026quantifying}. Throughout this subsection, we assume that $U(g)$ and $U'(g)$ are ordinary continuous unitary representations.

We take the joint closure of the input and output time evolutions,
\begin{align}
    &\mathbb T:=\overline{\{(\ee^{-itH},\ee^{-itH'})\mid t\in\mathbb R\}}\subset U(\HH)\times U(\HH'),
    \label{eq:thermo-torus}
\end{align}
which is a compact abelian Lie group. Both evolutions use the same time parameter. For $\tau=(V,V')\in\mathbb T$, we write $V(\tau):=V$ and $V'(\tau):=V'$ for its two component representations. Because the $G$ representations commute with the Hamiltonians, they commute with the respective component representations of $\mathbb T$. We define a compact Lie group $\mathbb J:=G\times\mathbb T$ with input and output representations
\begin{align}
    &W(g,\tau):=U(g)V(\tau),
    \label{eq:thermo-joint-input-representation}\\
    &W'(g,\tau):=U'(g)V'(\tau).
    \label{eq:thermo-joint-output-representation}
\end{align}
For any finite input and output copy numbers, covariance under time translations is equivalent by continuity to covariance under $\mathbb T$, and covariance under both factors is equivalent to covariance under their product action. Consequently,
\begin{align}
    &R_{\TC_G}(\rho\to\sigma)=R_{\Cov_{\mathbb J}}(\rho\to\sigma).
    \label{eq:thermo-compactification}
\end{align}

We next introduce the metric adjusted quantum geometric tensors. We write $K$ for either $\mathbb J$ or $G$, and $(W_K,W'_K)=(W,W')$ for $K=\mathbb J$ and $(W_K,W'_K)=(U,U')$ for $K=G$. We choose a common real basis of the Lie algebra of $K$ and denote the corresponding Hermitian generators by $X_a^K$ and $X_a^{\prime K}$, using the convention of Subsec.~\ref{sec:locc-qgt}. Following Eqs.~(8), (10), and~(12) of Ref.~\cite{yamaguchi2026quantifying}, for $\omega=\sum_k\mu_k\proj k$ we define the metric adjusted QGT by
\begin{align}
    &(Q^q_{\omega,K})_{ab}:=q(1-q)\sum_{\substack{k,l\\(1-q)\mu_l+q\mu_k>0}}\frac{(\mu_k-\mu_l)^2\langle l|X_a^K|k\rangle\langle k|X_b^K|l\rangle}{(1-q)\mu_l+q\mu_k},\qquad\forall q\in(0,1),
    \label{eq:thermo-qgt-interior}\\
    &(Q^1_{\omega,K})_{ab}:=\tr\bigl(\omega X_a^K(I-\Pi_\omega)X_b^K\bigr),
    \label{eq:thermo-qgt-endpoint}
\end{align}
where $\Pi_\omega$ is the support projector of $\omega$. The endpoint is the continuous extension as $q\to1$. For the output state, we use the generators $X_a^{\prime K}$. These tensors are Hermitian positive-semidefinite matrices.

We define the symmetry subgroups of the input and output states within the common group $K$ by
\begin{align}
    &\Sym_K(\rho):=\{k\in K\mid W_K(k)\rho W_K(k)^\dagger=\rho\},
    \label{eq:thermo-input-stabilizer}\\
    &\Sym_K(\sigma):=\{k\in K\mid W'_K(k)\sigma W'_K(k)^\dagger=\sigma\}.
    \label{eq:thermo-stabilizers}
\end{align}
By Theorem~1 and Eqs.~(14) and~(15) of Ref.~\cite{yamaguchi2026quantifying}, if $\Sym_K(\rho)\subset\Sym_K(\sigma)$, then
\begin{align}
    &R_{\Cov_K}(\rho\to\sigma)=\sup\{r\geq0\mid Q^q_{\rho,K}\succeq rQ^q_{\sigma,K}\quad\forall q\in[1/2,1]\}.
    \label{eq:thermo-external-qgt}
\end{align}
Otherwise, the rate is zero. Combining this characterization and Eq.~\eqref{eq:thermo-compactification} with Theorems~\ref{thm:TO-rate} and~\ref{thm:GP-rate}, we obtain the following corollary.

\begin{corollary}[QGT characterization of symmetric TO and GP conversion rates]\label{cor:thermo-qgt}
    Under the assumptions of Theorem~\ref{thm:TO-rate}, suppose that the representations are ordinary unitary representations. We take either $(\mathcal O,K)=(\TO_G,\mathbb J)$ or $(\mathcal O,K)=(\GP_G,G)$, with $\mathbb J$ defined above. If $\Sym_K(\rho)\subset\Sym_K(\sigma)$, then
    {\color{black}
\begin{align}
    &R_{\mathcal O}(\rho\to\sigma)=\sup\left\{r\geq0\ \middle|\ D_\rho\geq rD_\sigma,\ Q^q_{\rho,K}\succeq rQ^q_{\sigma,K}\quad\forall q\in[1/2,1]\right\}.
    \label{eq:thermo-qgt-corollary}
\end{align}
}
    Otherwise, $R_{\mathcal O}(\rho\to\sigma)=0$.
\end{corollary}

For TO, both the symmetry subgroup and the metric adjusted QGTs must be evaluated for the joint action of $G$ and $\mathbb T$, including the cross components of the tensors.

\section{Discussion}\label{sec:discussion}

In this work, we have clarified how imposing Lie group symmetries affects the asymptotic conversion rates in several resource theories. Theorems~\ref{thm:locc-rate}, \ref{thm:TO-rate}, and~\ref{thm:GP-rate} show that the optimal rates under $G$-covariant LOCC, TO, and GP are given by the minimum of the unrestricted resource-conversion rate (the GP rate for TO) and the rate under covariance alone, including time translations jointly with $G$ in the TO case. The formula holds for bipartite pure states with positive input entanglement for LOCC and arbitrary finite-dimensional states for TO and GP. Proposition~\ref{prop:locc-product-obstruction} shows that counterexamples exist in the absence of input entanglement for every positive-dimensional compact Lie group. Furthermore, Corollaries~\ref{cor:locc-qgt} and~\ref{cor:thermo-qgt} express these rates in terms of quantum geometric tensors and symmetry subgroups for ordinary unitary representations.

As a special case of our results, Corollary~\ref{cor:ordinary-TO} determines the optimal asymptotic conversion rate under thermal operations without additional symmetry constraints. The rate is the minimum of the rates under Gibbs-preserving operations and time-translation-covariant operations. This resolves the general state-conversion problem under thermal operations, including conversions between arbitrary mixed states on systems with different Hamiltonians. Our result also shows that thermal operations and time-translation-covariant Gibbs-preserving operations yield the same asymptotic conversion rate despite their different single-copy state-conversion capabilities~\cite{ding2021gap}.

Our results extend part of the results for multi-resource theories involving finite-group asymmetry established in Ref.~\cite{mitsuhashi2026finite} to compact Lie groups. However, in the finite-group case, analogous conversion laws have been established for a broader class of resource theories and states, including LOCC for arbitrary multipartite mixed states and magic-state conversion under Clifford symmetries. To what extent these results can be extended to settings with continuous symmetries remains an open question.

A common feature of our proofs for entanglement and thermodynamics is that we separate the leading amount of the resource from the degrees of freedom retaining the information about the group orbit. By compressing these degrees of freedom into smaller systems, we implement the channels required for the conversion using a sublinear amount of the resource and subsequently reconstruct the target states. Although the specific implementations differ, as in Lemmas~\ref{lem:locc-simulation}, \ref{lem:TO-simulation}, and~\ref{lem:GP-simulation}, this common strategy suggests a possible approach to more general multi-resource theories involving continuous symmetries.

An important direction for future research is to extend Theorem~\ref{thm:locc-rate} to mixed states and multipartite systems. In these more general settings, it is unclear whether the entanglement required to implement channels on the compressed systems can be extracted while retaining the information and resources needed to reconstruct the target states. Other open questions include the characterization of finite-copy conversion errors and second-order asymptotic conversion rates beyond stationary targets~\cite{lipka2024quantum}, as well as the effect of restrictions on the size and energy range of thermal baths.

\section*{Acknowledgments}
The authors wish to thank 
Kaito Watanabe, 
Ryota Matsuda, 
Koji Yamaguchi, 
Yui Kuramochi, 
and Tomohiro Shitara 
for insightful discussions. 
Y.M. was supported by 
the RIKEN SPDR Program and 
the Hakubi projects of RIKEN.
H.T. was supported by 
JSPS Grants-in-Aid for Scientific Research No. JP25K00924, 
MEXT KAKENHI Grant-in-Aid for Transformative Research Areas B “Quantum Energy Innovation” Grant Numbers 24H00830 and 24H00831, 
JST FOREST No. JPMJFR2365, 
JST MOONSHOT No. JPMJMS256E and 
Royal Society International Collaboration Awards 2025 Flexigrant number ICA/R2/252240.

Note Added: During the preparation of this article, we became aware of independent work by 
Tatsuya Yamanouchi, 
Fuga Ishii, and 
Naoto Shiraishi, which appeared on arXiv concurrently with the present work. 
Both works independently establish the same asymptotic conversion rate under thermal operations in the absence of additional symmetry constraints. 
The present work also determines conversion rates under thermal operations, Gibbs-preserving operations, and LOCC in the presence of additional Lie group symmetry constraints. 

\appendix
\section{Auxiliary estimates and constructions}\label{app:auxiliary}
We collect standard Schur--Weyl estimates and auxiliary constructions used in the proofs of the operational rate theorems.

\subsection{Schur--Weyl dimensions and spectral concentration}\label{app:common-schur}
We collect the standard estimates for the Schur--Weyl decomposition used in the proofs of Lemmas~\ref{lem:locc-typical} and~\ref{lem:TO-typical} and in bounding the dimensions of the compressed systems in Subsecs.~\ref{sec:locc-separation} and~\ref{sec:TO-separation}.
For $\lambda\in Y_{n,d}$, the label count and Weyl dimension formula give~\cite{christandl2006spectra}
\begin{align}
    &|Y_{n,d}|\leq(n+1)^{d-1},
    \label{eq:TO-label-count}\\
    &\dim\QQ_{n,\lambda}=\prod_{1\leq i<j\leq d}\frac{\lambda_i-\lambda_j+j-i}{j-i}\leq(n+1)^{\frac{d(d-1)}2}.
    \label{eq:TO-Q-dim}
\end{align}
The multiplicity estimates used in universal entanglement concentration~\cite{matsumoto2007universal} have the following form (Eq.~(6.16) of Ref.~\cite{harrow2005applications}), with $\widehat\lambda:=\lambda/n$ and $h$ the Shannon entropy:
\begin{align}
    &\frac{\ee^{nh(\widehat\lambda)}}{(n+d)^{\frac{d(d+1)}2}}\leq\dim\MM_{n,\lambda}\leq\ee^{nh(\widehat\lambda)}.
    \label{eq:common-multiplicity-bounds}
\end{align}
For any probability vector $p$ of length $d$, uniformly over labels with $\|\widehat\lambda-p\|_1\leq n^{\alpha-1}$ for $\alpha\in(1/2,1)$, the above estimate and uniform continuity of $h$ imply
{\color{black}
\begin{align}
    &\left|\frac{\ln(\dim\MM_{n,\lambda})}{n}-h(p)\right| \leq\frac{d(d+1)\ln(n+d)}{2n}+|h(\widehat\lambda)-h(p)|\to0.
    \label{eq:common-multiplicity-limit}
\end{align}
}

For a state with ordered eigenvalues $p$, we write $p_{n,\lambda}$ for the Schur-label probabilities of its $n$th tensor power. The Keyl--Werner spectral estimate~\cite{keyl2001estimating}, in the finite-$n$ form of Theorem~1 and Eq.~(9) of Ref.~\cite{christandl2006spectra}, gives
\begin{align}
    &p_{n,\lambda}\leq(n+1)^{\frac{d(d-1)}2}\ee^{-nD(\widehat\lambda\Vert p)}.
    \label{eq:common-schur-probability}
\end{align}
Here $D(\widehat\lambda\Vert p)=\infty$ when $\widehat\lambda$ has weight outside the support of $p$. Combining this estimate with Pinsker's inequality and Eq.~\eqref{eq:TO-label-count}, we obtain
\begin{align}
    &\sum_{\lambda:\|\widehat\lambda-p\|_1>n^{\alpha-1}}p_{n,\lambda}\leq(n+1)^{\frac{(d-1)(d+2)}2}\ee^{-\frac{n^{2\alpha-1}}2}\to0.
    \label{eq:common-schur-tail}
\end{align}

\subsection{Block-controlled thermal operations}\label{app:TO-controlled}
Thermal operations conditioned on projective measurements whose projectors commute with the Hamiltonian can be implemented by energy-preserving controlled unitaries; see Lemma~S.5 of Ref.~\cite{watanabe2026universal}. The following lemma retains the control system and its within-block quantum correlations, as needed in Lemmas~\ref{lem:TO-separation} and~\ref{lem:TO-reconstruction}.
\begin{lemma}[Thermal control by invariant blocks]\label{lem:TO-controlled}
    Let $C$ be a finite-dimensional system with Hamiltonian $H_C$ and let $\{\Pi_\lambda\}_{\lambda\in L}$ be a finite orthogonal resolution of $I_C$ satisfying $[\Pi_\lambda,H_C]=0$. Suppose that each $\mathcal N_\lambda:A\to B$ is a TO between the same finite-dimensional input and output systems at the same inverse temperature. Then there exists a TO $\mathcal N:CA\to CB$ such that every block-diagonal input $Z=\sum_\lambda Z_\lambda$, with $Z_\lambda=(\Pi_\lambda\otimes I_A)Z(\Pi_\lambda\otimes I_A)$, satisfies
    \begin{align}
        &\mathcal N(Z)=\sum_{\lambda\in L}(\id_C\otimes\mathcal N_\lambda)(Z_\lambda).
        \label{eq:TO-controlled-channel}
    \end{align}
\end{lemma}
\begin{proof}
    Using Eq.~\eqref{eq:TO-implementation}, we represent each $\mathcal N_\lambda$ by an energy-preserving unitary $U_\lambda$ on $ABE_\lambda$, with $B$ and $E_\lambda$ initially Gibbs. We use a common output system $B$ and append the product bath $\bigotimes_{\mu\in L}\gamma_{E_\mu}$. We extend $U_\lambda$ by identities on the other baths to obtain $\widetilde U_\lambda$. The unitary
    \begin{align}
        &U_{\mathrm{ctrl}}:=\sum_{\lambda\in L}\Pi_\lambda\otimes\widetilde U_\lambda
        \label{eq:TO-controlled-unitary}
    \end{align}
    commutes with $H_C+H_A+H_B+\sum_\mu H_{E_\mu}$. Discarding $A$ and the baths gives Eq.~\eqref{eq:TO-controlled-channel}.
\end{proof}

\subsection{Thermal conversion of states uniform on an energy subspace}\label{app:TO-thermal}
We use thermo-majorization for energy-diagonal states~\cite{horodecki2013fundamental} and the arbitrary-accuracy implementation of classical Gibbs-preserving maps with finite heat baths in Sec.~3.4 of Ref.~\cite{shiraishi2020two}. The following lemma gives the distillation and formation costs needed in Lemmas~\ref{lem:TO-separation}, \ref{lem:TO-reconstruction}, and~\ref{lem:TO-simulation}.
\begin{lemma}[Distillation and formation on one energy eigenspace]\label{lem:TO-thermal}
    Let $A$ be a finite-dimensional system with Hamiltonian $H_A$ and Gibbs state $\gamma_A$ at inverse temperature $\beta>0$. Let $P\neq0$ be a projection whose range lies in the energy-$e$ eigenspace of $H_A$. We write $\xi_P:=P/\tr(P)$. Its free-energy quantity is
    \begin{align}
        &D(\xi_P\Vert\gamma_A)=\beta e+\ln(Z_A)-\ln(\tr(P))=-\ln(\tr(P\gamma_A)).
        \label{eq:TO-energy-subspace-cost}
    \end{align}
    For every nonnegative integer $l$, the conversion $\xi_P\to\kappa_l$ is possible to arbitrary trace-distance accuracy by finite-bath TOs if $l\ln(2)\leq D(\xi_P\Vert\gamma_A)$. The reverse conversion $\kappa_l\to\xi_P$ is possible to arbitrary accuracy if $l\ln(2)\geq D(\xi_P\Vert\gamma_A)$.
\end{lemma}
\begin{proof}
    We diagonalize $P$ within its energy eigenspace by an energy-preserving unitary. Since $P\gamma_AP=\ee^{-\beta e}P/Z_A$, the state $\xi_P$ is the Gibbs distribution conditioned on the support of $P$. Its normalized thermo-majorization curve and that of $\kappa_l$ are
    \begin{align}
        &L_{\xi_P}(x)=\min\{\ee^{D(\xi_P\Vert\gamma_A)}x,1\},\quad 0\leq x\leq1,
        \label{eq:TO-energy-subspace-curve}\\
        &L_{\kappa_l}(x)=\min\{2^lx,1\},\quad 0\leq x\leq1.
        \label{eq:TO-energy-subspace-lorenz}
    \end{align}
    The respective curve orderings give the two resource inequalities, including equality. To compare the different systems, we append Gibbs states and compare $\xi_P\otimes\gamma_{B_l}$ with $\gamma_A\otimes\kappa_l$ on $AB_l$; this preserves the normalized curves. Thermo-majorization~\cite{horodecki2013fundamental} gives the corresponding classical Gibbs-preserving map, and Sec.~3.4 of Ref.~\cite{shiraishi2020two} gives a finite-bath approximation to any prescribed accuracy. A doubly stochastic operation in each total-energy eigenspace can be realized as a finite mixture of energy-preserving permutations by Birkhoff's theorem; the Gibbs-flag construction below realizes such mixtures as TOs. Discarding the unwanted system yields the required conversion.
\end{proof}

\subsection{Exact symmetrization of channels}\label{app:TO-twirling}
We now give a common symmetrization argument for the three operational rate theorems. We use compactness and finite convex combinations, without assuming that the operation classes are topologically closed.

\begin{lemma}[Exact symmetrization of channels]\label{lem:TO-twirling}
    Let $A,B$ be finite-dimensional systems carrying continuous projective unitary representations of a compact group $G$, with corresponding conjugation actions $\mathcal U_g$ and $\mathcal U'_g$. Let $\mathcal O$ be a convex class of CPTP maps from $A$ to $B$ that is closed under pre- and post-processing by these conjugation actions. For every $\mathcal N\in\mathcal O$, the channel
    \begin{align}
        &\overline{\mathcal N}:=\int_G\mathcal U'_{g^{-1}}\circ\mathcal N\circ\mathcal U_g\,dg
        \label{eq:TO-thermal-twirl}
    \end{align}
    belongs to $\mathcal O\cap\Cov_G$, where $dg$ is normalized Haar measure.
\end{lemma}
\begin{proof}
    Each channel in the integrand belongs to $\mathcal O$. More generally, the Haar average of a continuous family of channels parametrized by a compact group is a finite convex combination of channels from the family: the image is compact in the finite-dimensional real vector space of Hermiticity-preserving maps, its convex hull is compact, and the Haar average belongs to this hull. Carath\'eodory's theorem therefore gives an exact finite representation of the average. In particular, $\overline{\mathcal N}\in\mathcal O$. Right invariance of Haar measure gives
    \begin{align}
        &\overline{\mathcal N}\circ\mathcal U_h=\mathcal U'_h\circ\overline{\mathcal N},\qquad\forall h\in G,
        \label{eq:TO-thermal-twirl-covariance}
    \end{align}
    so the average is $G$-covariant.
\end{proof}

The operation classes used in Theorems~\ref{thm:locc-rate}, \ref{thm:TO-rate}, and~\ref{thm:GP-rate} satisfy these assumptions. For LOCC, the group unitaries are local, and finite convex combinations are implemented by sampling a classical index and communicating it to the other party. For GP, the group unitaries preserve the Gibbs states, and convexity follows directly from Gibbs preservation. For TO, the group unitaries preserve energy. We verify convexity by a Gibbs flag: for TOs $\mathcal N_j:A\to B$ and positive probabilities $w_j$, we use a common output system $B$, the product of the baths, and a flag $F$ with Hamiltonian and Gibbs state
\begin{align}
    &H_F:=-\beta^{-1}\sum_j\ln(w_j)\proj j,
    \label{eq:TO-twirl-flag-H}\\
    &\gamma_F=\sum_jw_j\proj j.
    \label{eq:TO-twirl-flag-state}
\end{align}
Writing $V_j$ for the energy-preserving branch unitary extended by identities on the other baths, we define
\begin{align}
    &U_{\mathrm{mix}}:=\sum_j\proj j\otimes V_j.
    \label{eq:TO-gibbs-mixture}
\end{align}
This unitary preserves total energy, and discarding the flag, input system, and baths realizes $\sum_jw_j\mathcal N_j$ as a finite-bath TO.

\subsection{Preparation of the initial pure qubits}\label{app:TO-bootstrap}
The following lemma supplies the initial pure qubits used in the proofs of Theorems~\ref{thm:TO-rate} and~\ref{thm:GP-rate} from a subset of the input copies.
\begin{lemma}[Orbit-uniform initial pure-state distillation]\label{lem:TO-bootstrap}
    Let $\rho\neq\gamma$ be a state on a finite-dimensional system with Hamiltonian $H$ and Gibbs state $\gamma$ at inverse temperature $\beta>0$. Let $U(g)$ be a continuous projective unitary representation of a compact Lie group $G$ commuting with $H$. Then there exist a constant $c_\rho>0$ and a sequence of finite-bath TOs $\mathcal S_k$ such that
    \begin{align}
        &\lim_{k\to\infty}\sup_{g\in G}\mathrm T(\mathcal S_k(\rho_g^{\otimes2k}),\kappa_{\lfloor c_\rho k\rfloor})=0.
        \label{eq:TO-bootstrap-bound}
    \end{align}
\end{lemma}
\begin{proof}
    We first construct a state that is independent of the group parameter and commutes with the Hamiltonian while retaining nonzero free energy. We then distill pure qubits from this state by using known asymptotic conversion results for energy-diagonal states.

    We write $\mathcal P_{H^{(2)}}$ for dephasing in the total-energy eigenspaces and define
    \begin{align}
        &\chi:=\int_G U(g)^{\otimes2}\mathcal P_{H^{(2)}}(\rho^{\otimes2})U(g)^{\dagger\otimes2}\,dg.
        \label{eq:TO-bootstrap-chi}
    \end{align}
    Total-energy dephasing is a TO (Lemma~S.1 of Ref.~\cite{watanabe2026universal}), and the collective group twirl is a TO by the finite-convex-average argument and Gibbs-flag construction of Subsec.~\ref{app:TO-twirling}. Since $[U(g),H]=0$, dephasing commutes with the group action, and Haar invariance shows that every $\rho_g^{\otimes2}$ is mapped to the same $\chi$. Moreover, $[\chi,H^{(2)}]=0$.

    We show that $\chi\neq\gamma^{\otimes2}$. The swap operator $F_{\mathrm{sw}}$ and $\gamma\otimes I$ are invariant under both dephasing and the collective group action. Hence
    \begin{align}
        &\tr(F_{\mathrm{sw}}\chi)=\tr(\rho^2),
        \label{eq:TO-bootstrap-positive}\\
        &\tr((\gamma\otimes I)\chi)=\tr(\gamma\rho).
        \label{eq:TO-bootstrap-gibbs-witness}
    \end{align}
    If $\chi=\gamma^{\otimes2}$, then $\tr(\rho^2)=\tr(\gamma\rho)=\tr(\gamma^2)$ and therefore $\tr((\rho-\gamma)^2)=0$, contradicting $\rho\neq\gamma$. Thus $D(\chi\Vert\gamma^{\otimes2})>0$.

    Since $\chi$ commutes with $H^{(2)}$, we work in a common eigenbasis and use the known asymptotic GP conversion theorem~\cite{wang2019resource,buscemi2019information}. For any $c_\rho>0$ with $c_\rho\ln(2)<D(\chi\Vert\gamma^{\otimes2})$, there are GP channels converting $\chi^{\otimes k}$ to $\kappa_{\lfloor c_\rho k\rfloor}$ with vanishing error. By dephasing the input and output in their energy eigenbases, we may take these channels to be classical Gibbs-preserving maps without increasing the error. For different input and output systems, we append the output Gibbs state, apply the classical map while preparing the input Gibbs state on the discarded system, and use the finite-bath approximation of Sec.~3.4 of Ref.~\cite{shiraishi2020two} on the joint system with trace-distance accuracy tending to zero. The composition with the two-copy dephasing and group twirl gives the required TOs $\mathcal S_k$, uniformly over $g\in G$.
\end{proof}


\begin{thebibliography}{99}
\bibitem{pollmann2010entanglement}
F.~Pollmann, A.~M.~Turner, E.~Berg, and M.~Oshikawa,
Entanglement spectrum of a topological phase in one dimension,
\href{https://doi.org/10.1103/PhysRevB.81.064439}{Phys. Rev. B \textbf{81}, 064439 (2010)}.

\bibitem{pretko2017subdimensional}
M.~Pretko,
Subdimensional particle structure of higher rank $U(1)$ spin liquids,
\href{https://doi.org/10.1103/PhysRevB.95.115139}{Phys. Rev. B \textbf{95}, 115139 (2017)}.

\bibitem{delrio2011thermodynamic}
L.~del Rio, J.~{\AA}berg, R.~Renner, O.~Dahlsten, and V.~Vedral,
The thermodynamic meaning of negative entropy,
\href{https://doi.org/10.1038/nature10123}{Nature \textbf{474}, 61--63 (2011)}.

\bibitem{lostaglio2015description}
M.~Lostaglio, D.~Jennings, and T.~Rudolph,
Description of quantum coherence in thermodynamic processes requires constraints beyond free energy,
\href{https://doi.org/10.1038/ncomms7383}{Nat. Commun. \textbf{6}, 6383 (2015)}.

\bibitem{lostaglio2015quantum}
M.~Lostaglio, K.~Korzekwa, D.~Jennings, and T.~Rudolph,
Quantum Coherence, Time-Translation Symmetry, and Thermodynamics,
\href{https://doi.org/10.1103/PhysRevX.5.021001}{Phys. Rev. X \textbf{5}, 021001 (2015)}.

\bibitem{chitambar2019quantum}
E.~Chitambar and G.~Gour,
Quantum resource theories,
\href{https://doi.org/10.1103/RevModPhys.91.025001}{Rev. Mod. Phys. \textbf{91}, 025001 (2019)}.

\bibitem{bennett1996concentrating}
C.~H.~Bennett, H.~J.~Bernstein, S.~Popescu, and B.~Schumacher,
Concentrating partial entanglement by local operations,
\href{https://doi.org/10.1103/PhysRevA.53.2046}{Phys. Rev. A \textbf{53}, 2046--2052 (1996)}.

\bibitem{brandao2013resource}
F.~G.~S.~L.~Brand\~ao, M.~Horodecki, J.~Oppenheim, J.~M.~Renes, and R.~W.~Spekkens,
Resource Theory of Quantum States Out of Thermal Equilibrium,
\href{https://doi.org/10.1103/PhysRevLett.111.250404}{Phys. Rev. Lett. \textbf{111}, 250404 (2013)}.

\bibitem{wang2019resource}
X.~Wang and M.~M.~Wilde,
Resource theory of asymmetric distinguishability,
\href{https://doi.org/10.1103/PhysRevResearch.1.033170}{Phys. Rev. Research \textbf{1}, 033170 (2019)}.

\bibitem{buscemi2019information}
F.~Buscemi, D.~Sutter, and M.~Tomamichel,
An information-theoretic treatment of quantum dichotomies,
\href{https://doi.org/10.22331/q-2019-12-09-209}{Quantum \textbf{3}, 209 (2019)}.

\bibitem{sparaciari2020first}
C.~Sparaciari, L.~del Rio, C.~M.~Scandolo, P.~Faist, and J.~Oppenheim,
The first law of general quantum resource theories,
\href{https://doi.org/10.22331/q-2020-04-30-259}{Quantum \textbf{4}, 259 (2020)}.

\bibitem{schuch2004nonlocal}
N.~Schuch, F.~Verstraete, and J.~I.~Cirac,
Nonlocal Resources in the Presence of Superselection Rules,
\href{https://doi.org/10.1103/PhysRevLett.92.087904}{Phys. Rev. Lett. \textbf{92}, 087904 (2004)}.

\bibitem{mitsuhashi2026finite}
Y.~Mitsuhashi and H.~Tajima,
A General Theory of Multi-Resource Theories Involving Finite-Group Asymmetry,
\href{https://arxiv.org/abs/2609.40255}{arXiv:2609.40255}.

\bibitem{sparaciari2017resource}
C.~Sparaciari, J.~Oppenheim, and T.~Fritz,
Resource theory for work and heat,
\href{https://doi.org/10.1103/PhysRevA.96.052112}{Phys. Rev. A \textbf{96}, 052112 (2017)}.

\bibitem{gour2022role}
G.~Gour,
Role of Quantum Coherence in Thermodynamics,
\href{https://doi.org/10.1103/PRXQuantum.3.040323}{PRX Quantum \textbf{3}, 040323 (2022)};
\href{https://doi.org/10.1103/PRXQuantum.4.040901}{PRX Quantum \textbf{4}, 040901(E) (2023)}.

\bibitem{shiraishi2025quantum}
N.~Shiraishi,
Quantum Thermodynamics with Coherence: Covariant Gibbs-Preserving Operation Is Characterized by the Free Energy,
\href{https://doi.org/10.1103/PhysRevLett.134.160402}{Phys. Rev. Lett. \textbf{134}, 160402 (2025)}.

\bibitem{shiraishi2025recovery}
N.~Shiraishi and R.~Takagi,
Recovery of the second law in fully quantum thermodynamics,
\href{https://arxiv.org/abs/2510.05642}{arXiv:2510.05642}.

\bibitem{yamanouchi2026optimal}
T.~Yamanouchi and N.~Shiraishi,
Optimal asymptotic pure-state conversion under thermal operations,
\href{https://arxiv.org/abs/2611.08974}{arXiv:2611.08974}.

\bibitem{companionletter}
Y.~Mitsuhashi and H.~Tajima,
Optimal Asymptotic Conversion Rates under Thermal Operations and Additional Symmetry Constraints (companion Letter).

\bibitem{yamaguchi2026pure}
K.~Yamaguchi, Y.~Mitsuhashi, T.~Shitara, and H.~Tajima,
Quantum Geometric Tensor Determines the Pure-State I.I.D. Conversion Rate in the Resource Theory of Asymmetry for Any Compact Lie Group,
\href{https://doi.org/10.1103/qqf6-x85b}{Phys. Rev. X \textbf{16}, 031028 (2026)}.

\bibitem{yamaguchi2026quantifying}
K.~Yamaguchi and H.~Tajima,
Quantifying Symmetry Breaking with Metric Adjusted Quantum Geometric Tensors,
\href{https://arxiv.org/abs/2609.11926v3}{arXiv:2609.11926v3}.

\bibitem{matsumoto2007universal}
K.~Matsumoto and M.~Hayashi,
Universal distortion-free entanglement concentration,
\href{https://doi.org/10.1103/PhysRevA.75.062338}{Phys. Rev. A \textbf{75}, 062338 (2007)}.

\bibitem{harrow2005applications}
A.~W.~Harrow,
\emph{Applications of coherent classical communication and the Schur transform to quantum information theory},
Ph.D. thesis, Massachusetts Institute of Technology (2005),
\href{https://arxiv.org/abs/quant-ph/0512255}{arXiv:quant-ph/0512255}.

\bibitem{blumekohout2014streaming}
R.~Blume-Kohout, S.~Croke, and D.~Gottesman,
Streaming universal distortion-free entanglement concentration,
\href{https://doi.org/10.1109/TIT.2013.2292135}{IEEE Trans. Inf. Theory \textbf{60}, 334--350 (2014)}.

\bibitem{nielsen1999conditions}
M.~A.~Nielsen,
Conditions for a class of entanglement transformations,
\href{https://doi.org/10.1103/PhysRevLett.83.436}{Phys. Rev. Lett. \textbf{83}, 436--439 (1999)}.

\bibitem{bennett1993teleporting}
C.~H.~Bennett, G.~Brassard, C.~Cr\'epeau, R.~Jozsa, A.~Peres, and W.~K.~Wootters,
Teleporting an unknown quantum state via dual classical and Einstein--Podolsky--Rosen channels,
\href{https://doi.org/10.1103/PhysRevLett.70.1895}{Phys. Rev. Lett. \textbf{70}, 1895--1899 (1993)}.

\bibitem{werner2001teleportation}
R.~F.~Werner,
All teleportation and dense coding schemes,
\href{https://doi.org/10.1088/0305-4470/34/35/332}{J. Phys. A: Math. Gen. \textbf{34}, 7081--7094 (2001)}.

\bibitem{horodecki2003entanglement}
M.~Horodecki, P.~W.~Shor, and M.~B.~Ruskai,
Entanglement breaking channels,
\href{https://doi.org/10.1142/S0129055X03001709}{Rev. Math. Phys. \textbf{15}, 629--641 (2003)}.

\bibitem{wilde2017quantum}
M.~M.~Wilde,
\href{https://www.markwilde.com/qit-notes.pdf}{\emph{Quantum Information Theory}}, 2nd ed.
(Cambridge University Press, Cambridge, 2017).

\bibitem{faist2021thermodynamic}
P.~Faist, M.~Berta, and F.~G.~S.~L.~Brand\~ao,
Thermodynamic Implementations of Quantum Processes,
\href{https://doi.org/10.1007/s00220-021-04107-w}{Commun. Math. Phys. \textbf{384}, 1709--1750 (2021)}.

\bibitem{alexander2026gibbs}
R.~Alexander,
Gibbs-preserving covariant maps requiring large amounts of free energy,
\href{https://arxiv.org/abs/2612.02405}{arXiv:2612.02405}.

\bibitem{watrous2018theory}
J.~Watrous,
\href{https://cs.uwaterloo.ca/~watrous/TQI/TQI.pdf}{\emph{The Theory of Quantum Information}}
(Cambridge University Press, Cambridge, 2018).

\bibitem{ding2021gap}
Y.~Ding, F.~Ding, and X.~Hu,
Exploring the gap between thermal operations and enhanced thermal operations,
\href{https://doi.org/10.1103/PhysRevA.103.052214}{Phys. Rev. A \textbf{103}, 052214 (2021)}.

\bibitem{lipka2024quantum}
P.~Lipka-Bartosik, C.~T.~Chubb, J.~M.~Renes, M.~Tomamichel, and K.~Korzekwa,
Quantum Dichotomies and Coherent Thermodynamics beyond First-Order Asymptotics,
\href{https://doi.org/10.1103/PRXQuantum.5.020335}{PRX Quantum \textbf{5}, 020335 (2024)}.

\bibitem{christandl2006spectra}
M.~Christandl and G.~Mitchison,
The Spectra of Quantum States and the Kronecker Coefficients of the Symmetric Group,
\href{https://doi.org/10.1007/s00220-005-1435-1}{Commun. Math. Phys. \textbf{261}, 789--797 (2006)}.

\bibitem{keyl2001estimating}
M.~Keyl and R.~F.~Werner,
Estimating the spectrum of a density operator,
\href{https://doi.org/10.1103/PhysRevA.64.052311}{Phys. Rev. A \textbf{64}, 052311 (2001)}.

\bibitem{watanabe2026universal}
K.~Watanabe and R.~Takagi,
Universal work extraction in quantum thermodynamics,
\href{https://doi.org/10.1038/s41467-026-69143-3}{Nat. Commun. \textbf{17}, 1857 (2026)}.

\bibitem{horodecki2013fundamental}
M.~Horodecki and J.~Oppenheim,
Fundamental limitations for quantum and nanoscale thermodynamics,
\href{https://doi.org/10.1038/ncomms3059}{Nat. Commun. \textbf{4}, 2059 (2013)}.

\bibitem{shiraishi2020two}
N.~Shiraishi,
Two constructive proofs on $d$-majorization and thermo-majorization,
\href{https://doi.org/10.1088/1751-8121/abb041}{J. Phys. A: Math. Theor. \textbf{53}, 425301 (2020)}.
\end{thebibliography}
\end{document}